\documentclass[aps,preprint,onecolumn,12pt,superscriptaddress,longbibliography,nofootinbib,showkeys,amsmath,amssymb]{revtex4-2}

\usepackage{amsmath,amssymb,amsthm,bm,braket,booktabs,graphicx,mathtools}
\usepackage{tikz}
\usetikzlibrary{arrows.meta,calc,positioning}
\usepackage[colorlinks=true,allcolors=blue]{hyperref}
\newcommand{\Tr}{\operatorname{Tr}}
\newcommand{\M}{\mathcal M}
\newcommand{\CST}[1]{\mathcal C_{\mathrm{ST}}^{(#1)}}
\newcommand{\id}{\mathbb I}
\newcommand{\ketbra}[2]{|#1\rangle\!\langle#2|}

\newtheorem{theorem}{Theorem}
\newtheorem{proposition}{Proposition}
\newtheorem{lemma}{Lemma}

\begin{document}

\title{Private randomness certification from joint spatiotemporal correlations}

\author{Zhi-Bo Chen}
\affiliation{School of Information Science and Technology, Southwest Jiaotong University, Chengdu 610031, China}
\author{Jian-Qiu Li}
\affiliation{School of Information Science and Technology, Southwest Jiaotong University, Chengdu 610031, China}
\author{Jun-Li Jiang}
\affiliation{School of Information Science and Technology, Southwest Jiaotong University, Chengdu 610031, China}
\author{Lei Wang}
\affiliation{School of Information Science and Technology, Southwest Jiaotong University, Chengdu 610031, China}
\author{Xiuyong Ding}
\affiliation{School of Information Science and Technology, Southwest Jiaotong University, Chengdu 610031, China}
\author{Xue Yang}
\affiliation{School of Information Science and Technology, Southwest Jiaotong University, Chengdu 610031, China}
\author{Yan-Han Yang}
\thanks{Corresponding authors: \href{mailto:mxluo@swjtu.edu.cn}{mxluo@swjtu.edu.cn}}
\affiliation{School of Information Science and Technology, Southwest Jiaotong University, Chengdu 610031, China}
\author{Ming-Xing Luo}
\thanks{Corresponding authors: \href{mailto:mxluo@swjtu.edu.cn}{mxluo@swjtu.edu.cn}}
\affiliation{School of Information Science and Technology, Southwest Jiaotong University, Chengdu 610031, China}
\affiliation{Hefei National Laboratory, University of Science and Technology of China, Hefei 230026, China}

\begin{abstract}
Both spatial and temporal correlations have been used to certify private randomness. This work investigates the following question: can the joint use of spatial and temporal data enhance certification capability when neither type of data alone is sufficient for certification? First, we construct a family of behaviors whose spatial and temporal correlations each admit classical models, but their combination rules out a common classical model without forward communication. Under a trusted-receiver assumption, we show that the joint data certify one full bit of private randomness, even in a regime where neither spatial nor temporal data alone certify any randomness. The construction requires neither quantum correlations between Alice and Bob nor incompatibility between early and late measurements. Furthermore, we establish a strictly positive asymptotic smooth min-entropy rate against sequential attacks with quantum memory. Extending the classical framework to allow forward communication yields a strict hierarchy of classical models. A generalized $W$-state construction shows that even with unlimited forward communication, one can still rule out any common classical model while all pairwise behaviors remain classical. These results provide a basis for private randomness certification at trusted network receivers supplied with quantum systems from untrusted sources.
\end{abstract}
\maketitle

\section{Introduction}
\label{sec:intro}

Bell nonlocality rules out local hidden-variable descriptions of observed spatial correlations~\cite{Bell1964,CHSH1969,Brunner2014}. It provides a well-established route to device-independent (DI) certification of private randomness, i.e., certification of measurement outcomes that remain unpredictable to an adversary holding quantum side information~\cite{Pironio2010,AcinMasanes2016,ZhangPRL2020}. The amount of certifiable randomness is not determined solely by the degree of Bell inequality violation: arbitrarily weak nonlocality can certify nearly maximal randomness~\cite{AcinMassarPironio2012}, whereas maximal nonlocality does not necessarily certify randomness for a fixed input~\cite{RamanathanLiuPironio}. Similar separation phenomena exist in scenarios with multiple measurement inputs~\cite{ZhangEtAl}. Quantitative trade-off relations further show that randomness certification depends on the observed behavior and the input used to generate randomness, rather than only on the numerical value of Bell inequality violation~\cite{WooltortonBrownColbeck}. Under different assumptions about devices and their causal structure, alternative methods certify randomness via quantum steering~\cite{Passaro2015,LiSteering2024} or temporal correlations~\cite{Nath2024,Sarkar2025}. In bipartite certification scenarios, the compatibility structure of measurements also constrains whether randomness can be certified for fixed inputs~\cite{LiEtAl}.

From the perspective of quantum foundations, Bell inequalities test whether spatial correlations admit local hidden-variable models~\cite{Bell1964,CHSH1969,Brunner2014}, whereas Leggett–Garg inequalities test whether temporal correlations are compatible with macroscopic realism supplemented by the assumption of noninvasive measurability~\cite{LeggettGarg1985,Emary2014,KoflerPRA2013,ClementeKofler2015}. Contextuality experiments generalize this consistency test to the question of whether data from different measurement contexts admit a common context-independent description~\cite{Spekkens2005,AbramskyBrandenburger2011,Budroni2022}. Unlike previous studies on sequential Bell scenarios~\cite{Gallego2014Sequential,Bowles2020,Hidden-Nonlocality-PRL1995,Hidden-Nonlocality-PRL2013}, this work focuses on whether spatial and temporal behaviors that each admit classical models necessarily admit a common classical model.

\begin{figure}
\centering
\includegraphics[width=0.63\linewidth]{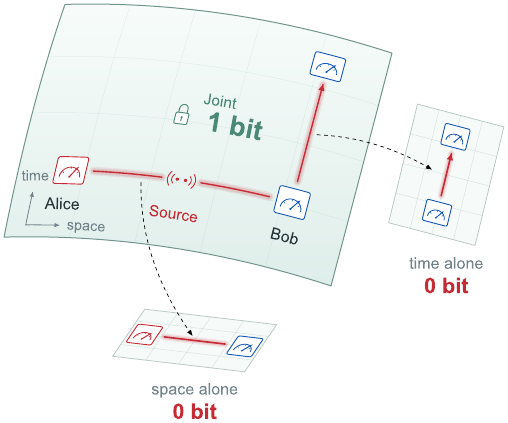}
\caption{Bipartite scenario combining two spatial measurement configurations and one local temporal measurement configuration. A source distributes systems to Alice and Bob. Eve can control the source and Alice’s device, and may retain quantum side information, while Bob’s measurement implementation is trusted. In our construction, neither spatial nor temporal data alone certify any private randomness, whereas their joint use certifies one bit.}
\label{Fig1}
\end{figure}

This work studies spatiotemporal nonclassicality (STN). It arises when spatial and temporal correlations each admit classical models, but cannot be reproduced by the same classical model under the condition of no forward communication. We present an explicit construction demonstrating that fully dephased Alice–Bob states~\cite{Modi2012} can also exhibit STN, even though both spatial behaviors are Bell-local, the temporal behavior admits a classical joint distribution, and each early measurement commutes with each late measurement. Under the condition that Bob’s measurements are trusted, we further prove that the combination of spatial and temporal data can certify one bit of private randomness conditioned on Alice’s announced outcome, whereas neither type of data alone is sufficient for certification, as illustrated in Fig.~\ref{Fig1}. This certification requires neither entanglement across the Alice–Bob split nor quantum discord across that split~\cite{Modi2012}, and all early measurements commute with all late measurements~\cite{Guhne2023}. The resulting separation phenomenon reveals the certification advantage gained by jointly using spatial and temporal information.

Section~\ref{sec:framework} defines the three-event scenario, temporal quasiprobabilities, and classical models. Section~\ref{sec:construction} presents a dephasing-invariant construction with an exact classicality threshold, determines the minimal receiver dimension under commuting early and late measurements, and defines the robustness of zero-communication nonclassicality. Section~\ref{sec:randomness} establishes the trusted-receiver protocol and its security against sequential attacks. Section~\ref{sec:zcn-randomness} relates robustness to private randomness, and Sec.~\ref{sec:forward} establishes a strict hierarchy of classical models allowing forward communication. Section~\ref{sec:discussion} discusses the implications of these results.

\section{Spatiotemporal Correlations and Classical Models}
\label{sec:framework}

\subsection{Spatiotemporal Scenario}
\label{sec:scenario}

We consider a bipartite source-distribution scenario where Bob’s receiver contains two measurement events arranged in temporal order. Here, forward communication refers to classical communication from an earlier time to a later time. In each round, the source distributes a bipartite system to Alice and Bob. The experiment involves three measurement events $A,B,C$, each with classical inputs and outputs. Event $A$ takes place in Alice’s laboratory, while $B$ and $C$ take place in Bob’s laboratory. In this correlation scenario, $A$ is spacelike separated from both $B$ and $C$. Events $B$ and $C$ are timelike separated, with $B$ occurring before $C$. Denote the inputs by $x\in\mathcal X$, $y\in\mathcal Y$, and $z\in\mathcal Z$, and the corresponding outputs by $a$, $b$, and $c$. Below we consider binary inputs $x,y,z\in\{0,1\}$ and binary outputs $a,b,c\in\{1,-1\}$. These definitions can be generalized to larger input and output alphabets.

\begin{figure}
\centering

\begin{tikzpicture}[
x=1cm,y=1cm,
tensor/.style={
draw=green!45!black,
fill=green!12,
rounded corners=3pt,
minimum width=0.72cm,
minimum height=0.72cm,
inner sep=1pt,
line width=0.9pt,
font=\large\itshape
},
io/.style={
->,
draw=black,
line width=1.15pt,
={Latex[length=2.10mm,width=1.55mm]}
},
axis/.style={
->,
line width=0.62pt,
={Latex[length=1.35mm,width=0.95mm]}
},
edge/.style={line width=0.75pt},
tedge/.style={
->,
blue!70!violet,
line width=0.90pt,
={Latex[length=1.8mm,width=1.25mm]}
},
star/.style={
fill=white,
inner sep=0.3pt,
font=\normalsize
}
]
% spatiotemporal scenario
\node[tensor] (A) at (1.65,1.90) {$A$};
\node[tensor] (B) at (4.45,1.90) {$B$};
\node[tensor] (C) at (4.45,4.45) {$C$};

% inputs and outputs
\draw[io] ($(A.north)+(0,0.45)$) node[above] {$x$} -- (A.north);
\draw[io] (A.south) -- ++(0,-0.45) node[below] {$a$};

\draw[io] ($(B.north)+(0,0.45)$) node[above] {$y$} -- (B.north);
\draw[io] (B.south) -- ++(0,-0.45) node[below] {$b$};

\draw[io] ($(C.north)+(0,0.45)$) node[above] {$z$} -- (C.north);
\draw[io] (C.south) -- ++(0,-0.45) node[below] {$c$};

% shared source
\draw[edge] (A.east) -- node[midway,star] {$$} (B.west);
\draw[edge] (A.north east) -- node[midway,star] {$$} (C.west);

% forward time evolution
\draw[tedge]
($(B.east)+(0.26,0.36)$) -- ($(C.east)+(0.26,-0.36)$)
node[midway,right=2pt,black] {$U(T)$};

% spatiotemporal axes
\draw[axis] (0.20,0.20) -- ++(0.85,0) node[right] {Space};
\draw[axis] (0.20,0.20) -- ++(0,0.75) node[above] {Time};

\end{tikzpicture}

\caption{Spacetime diagram of the three-event correlation scenario. Alice’s measurement event $A$ is spacelike separated from both of Bob’s events $B$ and $C$; under local unitary evolution $U(T)$, $B$ is causally prior to $C$. Pairwise statistics are collected in three configurations $A$–$B$, $A$–$C$, and $B$–$C$ by repeating the experiment with the same source.}
\label{fig:spacetime}
\end{figure}
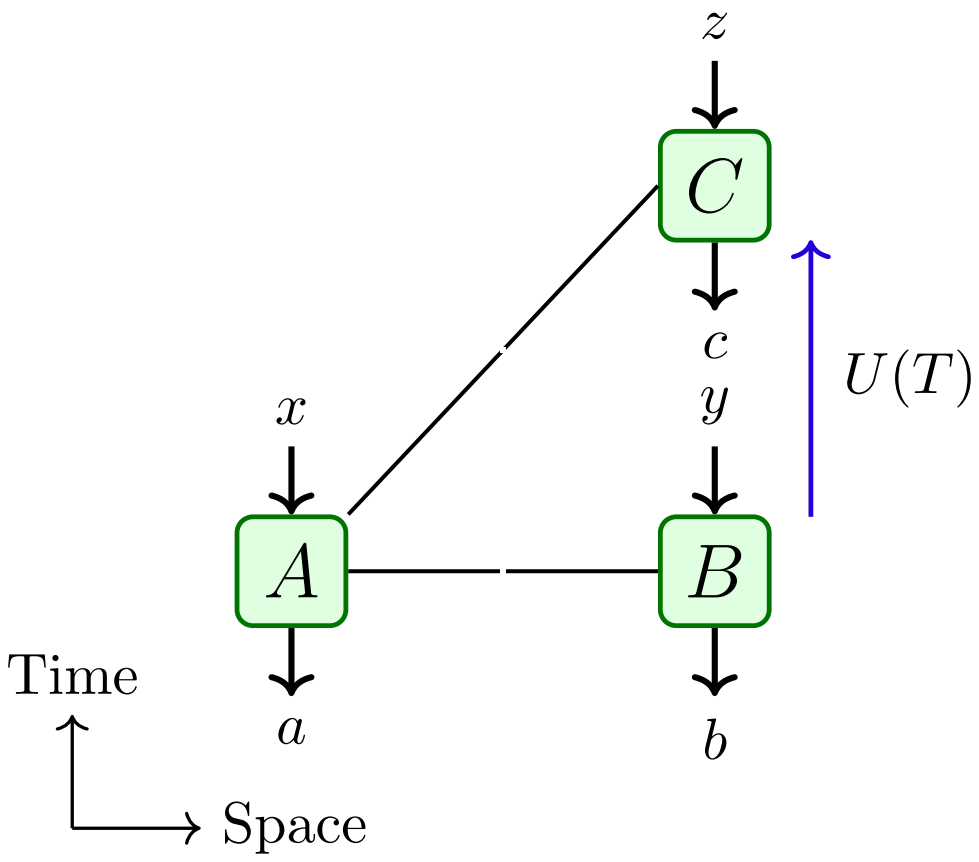

The same source is used repeatedly, and each use is assigned to one of three measurement configurations: $A$–$B$, $A$–$C$, or $B$–$C$. The three configurations are shown in Fig.~\ref{fig:spacetime}. In the $A$–$B$ case, Alice and Bob use inputs $x$ and $y$ and obtain outcomes $a$ and $b$, respectively, yielding $P_{AB}(a,b|x,y)$. The $A$–$C$ case is defined analogously, yielding $P_{AC}(a,c|x,z)$. Spacelike separation does not require these measurements to be simultaneous in some chosen reference frame. In the $B$–$C$ case, Bob first performs the measurement labeled $y$ and obtains outcome $b$; he then performs the measurement labeled $z$ and records outcome $c$. We distinguish the observed sequential distribution from the temporal quasiprobability $Q_{BC}(b,c|y,z)$ defined below. We refer to
\begin{equation}
\M=\{P_{AB}(a,b|x,y),\,P_{AC}(a,c|x,z),\,Q_{BC}(b,c|y,z)\}
\label{eq:data}
\end{equation}
as the spatiotemporal behavior. Here, pairwise statistics are collected in different experimental runs using the same source.

Across all experimental rounds, each measurement label refers to the same physical observable whenever it is implemented. However, in the sequential scenario, the earlier measurement typically disturbs Bob’s subsystem, so the outcome statistics of the later measurement do not necessarily agree with those obtained when measuring $C_z$ alone~\cite{Gherardini2024,Fritz2010,KoflerPRA2013,Clemente2016}. To preserve the undisturbed single-time marginals, we represent temporal data using quasiprobability distributions~\cite{Gherardini2024,Kirkwood1933,Dirac1945,MargenauHill1961,Halliwell2016}. In the Heisenberg picture, the quantum state $\rho$ remains unchanged, and the local unitary evolution $U(T)$ between events $B$ and $C$ is absorbed into the late-time observable $C_z = U^\dagger(T) C_z(t_0) U(T)$. Let $\Pi^B_{b|y}=\frac{1}{2}(\id+bB_y)$ and $\Pi^C_{c|z}=\frac{1}{2}(\id+cC_z)$ be the spectral projectors of the binary projective observables $B_y$ and $C_z$, respectively. The Kirkwood–Dirac (KD) quasiprobability is $q(b,c|y,z)=\Tr[\Pi^C_{c|z}\Pi^B_{b|y}\rho_B]$, where $\rho_B=\Tr_A\rho$; taking its real part defines the Margenau–Hill (MH) quasiprobability~\cite{MargenauHill1961,Gherardini2024,Lostaglio2023KD}:
\begin{equation}
Q_{BC}(b,c|y,z)
=\mathrm{Re}\,\Tr\!\left(\Pi^C_{c|z}\Pi^B_{b|y}\rho_B\right) =\tfrac12\Tr\!\left[\rho_B\left\{\Pi^B_{b|y},\Pi^C_{c|z}\right\}\right],
\end{equation}
where $\{X,Y\}=XY+YX$ denotes the anticommutator. By construction, the marginals of $Q_{BC}$ agree with the undisturbed single-time Born probabilities measured in the spatial configurations:
\begin{equation}
\begin{gathered}
\sum_a P_{AB}(a,b|x,y) = \sum_c Q_{BC}(b,c|y,z) = p(b|y), \\
\sum_a P_{AC}(a,c|x,z) = \sum_b Q_{BC}(b,c|y,z) = p(c|z),
\end{gathered}
\end{equation}
where $p(b|y)=\Tr[(\id\otimes\Pi^B_{b|y})\rho]$ and $p(c|z)=\Tr[(\id\otimes\Pi^C_{c|z})\rho]$.

For binary projective measurements, the two-time MH correlation function is $\langle B_y C_z\rangle_{\rm t}=\sum_{b,c=\pm1} bc\, Q_{BC}(b,c|y,z)=\frac{1}{2}\Tr[\rho_B\{B_y,C_z\}]$. Under the Lüders state update rule, this quantity is identical to the sequential-measurement correlation function~\cite{Halliwell2016}:
\begin{equation}
\langle B_y C_z\rangle_{\rm t} = \sum_{b=\pm1} b\,\Tr\!\left(C_z \Pi^B_{b|y}\rho_B \Pi^B_{b|y}\right) = \langle B_y C_z\rangle_{\rm seq}.
\end{equation}
Moreover, since the outcomes are binary, $Q_{BC}$ is fully determined by the undisturbed single-time expectation values $\langle B_y\rangle=\Tr(\rho_B B_y)$, $\langle C_z\rangle=\Tr(\rho_B C_z)$, and the temporal correlation function:
\begin{equation}\label{eq:temporal-moments}
Q_{BC}(b,c|y,z) = \frac{1}{4}\left[1 + b\langle B_y\rangle + c\langle C_z\rangle + bc\langle B_y C_z\rangle_{\rm t}\right].
\end{equation}
Hence, $Q_{BC}$ can be reconstructed from sequential correlation functions and single-time averages of separate measurements, without reconstructing the full KD distribution~\cite{LupuGladstein2022} (see Appendix~\ref{app:classical}). When early and late observables commute, i.e., $[B_y,C_z]=0$, then $Q_{BC}(b,c|y,z)=\Tr(\rho_B \Pi^B_{b|y}\Pi^C_{c|z})$ directly equals the usual sequential probability distribution. The main construction below satisfies this commutation condition.

\subsection{Classical Models with Zero Forward Communication}
\label{sec:zerocomm}

Bell locality and Leggett–Garg macrorealism with noninvasive measurability both concern whether observed correlations admit an underlying classical description~\cite{Bell1964,Brunner2014,Emary2014}. Here, we study whether the spatial and temporal behaviors $P_{AB}$, $P_{AC}$, and $Q_{BC}$ admit a common classical model. Specifically, a spatiotemporal behavior $\M=\{P_{AB},P_{AC},Q_{BC}\}$ is said to admit a classical model with zero forward communication if there exists a hypothetical joint distribution of the form
\begin{equation}\label{eq:H0}
P_{\rm hyp}(a,b,c|x,y,z)
=\sum_\lambda q_\lambda P_A(a|x,\lambda)P_B(b|y,\lambda)  P_C(c|z,\lambda),
\end{equation}
where $q_\lambda\ge 0$, $\sum_\lambda q_\lambda=1$, and the response functions $P_A$, $P_B$, and $P_C$ are normalized, such that their pairwise marginals reproduce the three observed behaviors:
\begin{gather}
\sum_c P_{\rm hyp}(a,b,c|x,y,z)=P_{AB}(a,b|x,y),\\
\sum_b P_{\rm hyp}(a,b,c|x,y,z)=P_{AC}(a,c|x,z),\\
\sum_a P_{\rm hyp}(a,b,c|x,y,z)=Q_{BC}(b,c|y,z).
\end{gather}
If no such model exists, $\M$ is said to exhibit zero-communication nonclassicality (ZCN).

Analogous to the Bell locality of the spatial behaviors $P_{AB}$ and $P_{AC}$, the temporal behavior $Q_{BC}$ is said to admit a temporal classical model if it can be written in the same hidden-variable form:
\begin{equation}
Q_{BC}(b,c|y,z)=\sum_\lambda q_\lambda P_B(b|y,\lambda) P_C(c|z,\lambda).
\label{eq:temporal-classical}
\end{equation}
Clearly, if any one of $P_{AB}$, $P_{AC}$, or $Q_{BC}$ does not admit a classical model, then $\M$ also does not admit the joint model in Eq.~\eqref{eq:H0}; this case is already covered by standard Bell nonclassicality or temporal nonclassicality~\cite{Brunner2014,Emary2014}. This work focuses on spatiotemporal nonclassicality (STN), meaning that both $P_{AB}$ and $P_{AC}$ are Bell-local, $Q_{BC}$ admits a temporal classical model~\eqref{eq:temporal-classical}, but the three together do not admit a common model of the form~\eqref{eq:H0}.

{\sloppy Let $\CST{0}$ denote the set of spatiotemporal behaviors admitting the model described by Eq.~\eqref{eq:H0}. For normalized binary behaviors with consistent marginals, membership in $\CST{0}$ is equivalent to the existence of a non-negative joint probability distribution $P_{\rm st}(\alpha_0,\alpha_1,\beta_0,\beta_1,\gamma_0,\gamma_1)$ over all six assigned outcomes $\alpha_x,\beta_y,\gamma_z\in\{\pm1\}$, whose pairwise marginals reproduce $P_{AB}$, $P_{AC}$, and $Q_{BC}$ (see Appendix~\ref{app:classical}). After absorbing local randomness into the shared variable $\lambda$, every element of $\CST{0}$ is a convex combination of $2^6=64$ deterministic assignments, so $\CST{0}$ forms a convex polytope (the same structure holds for any finite alphabet). Since the maximum and minimum of any linear functional of single-event expectation values and pairwise correlation functions over $\CST{0}$ are attained at deterministic vertices, valid classical bounds can be obtained directly by extremizing the corresponding expression over all $\alpha_x,\beta_y,\gamma_z\in\{\pm1\}$. Evaluating the deterministic expression in this way yields the linear inequality
\begin{equation}\label{eq:witness}
\begin{split}
&\langle A_0\rangle+\langle B_1\rangle+\langle C_0\rangle-\langle C_1\rangle
-\langle A_0 C_0\rangle_{\rm s}-\langle A_0 B_1\rangle_{\rm s}+\langle A_0 C_1\rangle_{\rm s} \\
&\quad{}-\langle B_0 C_0\rangle_{\rm t}-\langle B_0 C_1\rangle_{\rm t}
-\langle B_1 C_0\rangle_{\rm t}+\langle B_1 C_1\rangle_{\rm t} \le 3
\end{split}
\end{equation}
which holds for every $\M\in\CST{0}$ (see Appendix~\ref{app:classical}), where $\langle A_x B_y\rangle_{\rm s}=\sum_{a,b=\pm1} ab\, P_{AB}(a,b|x,y)$ and $\langle A_x C_z\rangle_{\rm s}=\sum_{a,c=\pm1} ac\, P_{AC}(a,c|x,z)$ are spatial correlation functions, and $\langle B_y C_z\rangle_{\rm t}=\sum_{b,c=\pm1} bc\, Q_{BC}(b,c|y,z)$ is the temporal correlation function. Any violation of Eq.~\eqref{eq:witness} witnesses ZCN.\par}

\section{Nonclassicality Revealed Only in the Joint Spatiotemporal Scenario}
\label{sec:construction}

\subsection{Spatiotemporal Nonclassicality}
\label{sec:dephased}

Consider the generalized three-qubit GHZ state~\cite{GHZ1989,Pan2001}, regarded as a bipartite quantum state: $|G_v\rangle=\sqrt{v}|0,0\rangle+\sqrt{1-v}|1,3\rangle$, where $|0\rangle_B=|00\rangle$ and $|3\rangle_B=|11\rangle$. In photonic entanglement distribution~\cite{Wang2020}, phase noise during long-distance transmission~\cite{Neumann2022} and storage may reduce the coherence of the distributed entangled state~\cite{Krutyanskiy2023}. We apply independent local dephasing channels to the three qubits, obtaining $\rho_{v,\kappa}=\mathcal{D}^{\otimes 3}(|G_v\rangle\!\langle G_v|)$, where $\mathcal{D}(\sigma)=\frac{1}{2}(1+\kappa)\sigma+\frac{1}{2}(1-\kappa)Z\sigma Z$ with dephasing parameter $\kappa\in[0,1]$. Here, Alice performs measurements $A_x$, Bob performs measurement $B_y$ in the early event and $C_z$ in the late event. Choose the following observables:
\begin{equation}
\begin{gathered}
A_0=A_1=Z,\quad B_0 = W(Z\otimes\id)W^\dagger,\quad B_1=W(X\otimes\id)W^\dagger,\\
C_0 = W\left(\id\otimes \frac{-(X+Z)}{\sqrt{2}}\right)W^\dagger,\quad C_1 = W\left(\id\otimes \frac{X-Z}{\sqrt{2}}\right)W^\dagger,\\
W=\frac12\begin{pmatrix} \sqrt{2}&0&0&\sqrt{2}\\
0&\sqrt{2}&\sqrt{2}&0\\
1&1&-1&-1\\
1&-1&1&-1
\end{pmatrix},
\end{gathered}
\label{eq:W}
\end{equation}
where $\id$ is the identity matrix and $X,Y,Z$ are the Pauli matrices.

For these observables, the full spatiotemporal behavior is independent of the dephasing strength $\kappa$: Alice’s measurement projectors are diagonal in the basis $\{|0\rangle_A,|1\rangle_A\}$, so the off-diagonal coherence terms of $\mathcal{D}^{\otimes 3}(|G_v\rangle\!\langle G_v|)$ contribute zero to $P_{AB}$ and $P_{AC}$; while $Q_{BC}$ depends only on Bob’s reduced state $\rho_B$, which is unaffected by local dephasing (see Appendix~\ref{app:dephased} for more details). Therefore, we directly study the fully dephased classical–classical state
\begin{equation}
\rho_v = v|0,0\rangle\!\langle 0,0| + (1-v)|1,3\rangle\!\langle 1,3|, \qquad 0\le v\le 1,
\label{eq:rhov}
\end{equation}
and denote the resulting spatiotemporal behavior by $\M_v$.

Since $\rho_v$ is separable across the $A|B$ bipartite split, both spatial behaviors $P_{AB}$ and $P_{AC}$ are Bell-local for all $0\le v\le 1$~\cite{Bell1964}. Furthermore, every early observable commutes with every late observable, i.e., $[B_y,C_z]=0$ for all $y,z\in\{0,1\}$, so $Q_{BC}$ directly equals the sequential measurement distribution. Evaluating the ZCN witness~\eqref{eq:witness} on $\M_v$ gives $1+\sqrt{2}(1+v)$ (Appendix~\ref{app:dephased}); this value exceeds the classical bound $3$ when $v>\sqrt{2}-1\approx 0.414$. In fact, this violation determines the exact classicality boundary of this family of behaviors.

\begin{proposition}\label{prop:threshold}
For the family of spatiotemporal behaviors $\M_v$ ($0\le v\le 1$) generated by Eqs.~\eqref{eq:W} and~\eqref{eq:rhov},
\begin{equation}
\M_v \in \CST{0} \quad\Longleftrightarrow\quad 0\le v\le \sqrt{2}-1.
\end{equation}
\end{proposition}
The converse direction is obtained by constructing explicit joint distributions at $v=0$ and $v=\sqrt{2}-1$ and taking convex combinations, as detailed in Appendix~\ref{app:dephased}.

To characterize the classicality of the temporal marginal behavior itself, we call a temporal behavior \emph{strongly classical} if $[B_y,C_z]=0$ for all $y,z$ and $Q_{BC}$ admits a temporal classical model of the form~\eqref{eq:temporal-classical}. For $\M_v$, an explicit temporal classical model exists over the entire range $0\le v\le v_*=(1+\sqrt{2})/3\approx 0.805$ (Appendix~\ref{app:dephased}). This range is maximal: the maximum absolute value of the temporal CHSH expression for $Q_{BC}$ is $\sqrt{2}\max\{1-v,|1-3v|\}$, which exceeds $2$ if and only if $v>v_*$. Therefore, in the interval $\sqrt{2}-1 < v \le (1+\sqrt{2})/3$, the behavior $\M_v$ exhibits STN: both spatial behaviors are Bell-local, the temporal behavior is strongly classical, but no zero-forward-communication classical model can reproduce all three behaviors simultaneously.

\subsection{Minimal Dimension and a Two-Qubit Example}
\label{sec:twoqubit}

We now investigate the minimal dimension of Bob’s Hilbert space required to produce STN when early and late observables commute.

\begin{proposition}\label{prop:dimension}
Suppose Alice and Bob share a state separable across the $A|B$ split, perform binary projective measurements, and early and late observables mutually commute, i.e., $[B_y,C_z]=0$ for all $y,z\in\{0,1\}$. Then ZCN (and hence STN) requires $\dim\mathcal{H}_B\ge 4$.
\end{proposition}

In dimension at most three, commutativity of early and late observables forces either $[B_0,B_1]=0$ or $[C_0,C_1]=0$. The common eigen-subspaces of the commuting observable pairs then yield a classical model within each term in the separable decomposition (Appendix~\ref{app:dimension}). The construction in Sec.~\ref{sec:dephased} achieves this lower bound.

However, once the commutation constraint between early and late measurements is relaxed, a two-qubit classical–classical state suffices to exhibit STN. Consider the shared state
\begin{equation}
\rho = \frac{1}{2}\bigl(|00\rangle\!\langle 00| + |11\rangle\!\langle 11|\bigr)
\label{eq:twoqubit-state}
\end{equation}
together with input-independent observables
\begin{equation}
A_0=A_1=Z, \quad
B_0=B_1=\tfrac12(Z+\sqrt{3}X),\quad C_0=C_1=\tfrac12(Z-\sqrt{3}X).
\label{eq:twoqubit-obs}
\end{equation}
All single-event expectation values vanish, i.e., $\langle A\rangle=\langle B\rangle=\langle C\rangle=0$, while the pairwise correlation functions are
\begin{equation}
\langle AB\rangle_{\rm s}=\langle AC\rangle_{\rm s}=\frac{1}{2}, \qquad \langle BC\rangle_{\rm t}=-\frac{1}{2}.
\label{eq:twoqubit-correlators}
\end{equation}
Separability again guarantees that both spatial behaviors are Bell-local. The temporal behavior $Q_{BC}(b,c|y,z)=(1-bc/2)/4$ is a joint probability distribution independent of $(y,z)$, and thus admits a temporal classical model. A common joint probability distribution over $(a,b,c)$ must satisfy an inequality of the same form as a Leggett–Garg inequality:
\begin{equation}
\langle AB\rangle_{\rm s} + \langle AC\rangle_{\rm s} - \langle BC\rangle_{\rm t} \le 1,
\label{eq:triangle}
\end{equation}
whose derivation is given in Appendix~\ref{app:classical}. The correlators in Eq.~\eqref{eq:twoqubit-correlators} give $3/2$. This violation occurs at a single fixed setting triple, and thus also rules out the forward-communication models of Sec.~\ref{sec:forward}.

\subsection{Quantifying Zero-Communication Nonclassicality}
\label{sec:robustness}

Although linear inequalities such as Eq.~\eqref{eq:witness} can detect ZCN, a quantitative measure is needed to compare nonclassical behaviors and to relate ZCN to operational tasks. Treating the classical polytope $\CST{0}$ as the free set, we quantify ZCN using the standard robustness~\cite{ChitambarGour2019}:
\begin{equation}
\mathcal{N}_{\rm ST}(\M)=\min\bigl\{r\ge 0\colon\, \M=(1+r)\M_1-r\M_2,\; \M_1,\M_2\in\CST{0}\bigr\},
\label{eq:robustness}
\end{equation}
where the linear combination acts termwise on $P_{AB}$, $P_{AC}$, and $Q_{BC}$. The ratio $r/(1+r)$ is the fraction of classical behavior $\M_2$ that must be mixed into $\M$ to obtain $\M_1\in\CST{0}$.

The minimum is finite and attainable on the affine space of normalized behaviors with consistent marginals. The robustness is convex, vanishes if and only if the behavior belongs to $\CST{0}$, and does not increase under any affine map that sends $\CST{0}$ to itself (Appendix~\ref{app:dephased}). Section~\ref{sec:zcn-randomness} relates it to the amount of certifiable private randomness.

\section{Private Randomness Certification in Spacetime}
\label{sec:randomness}

\subsection{Trusted-Receiver Protocol and Certification}
\label{sec:single}

Fully device-independent (DI) randomness certification~\cite{Pironio2010,AcinMasanes2016} does not require modeling the internal workings of measurement devices, but demands Bell inequality violations under strict experimental and causal conditions~\cite{Hensen2015,Liu2021DI}. However, in quantum network environments, the receiving node that ultimately extracts randomness can typically be calibrated and shielded, while distribution sources and remote terminals remain untrusted~\cite{BranciardPRA2012,Walk2016}. Below we study private randomness certification in this trusted-receiver scenario.

Eve can prepare an arbitrary tripartite state $\rho_{ABE}$, send systems $A$ and $B$ to Alice and Bob, respectively, and keep $E$ as quantum side information. Both the source and Alice’s device are untrusted. Eve’s quantum side information includes any quantum memory retained by Alice’s device~\cite{Uola2020}. Bob trusts the measurements $B_y$ and $C_z$, the effective Hilbert space $\mathcal{H}_B=\mathcal{H}_0\otimes\mathcal{H}_1$, the privacy and independence of his measurement setting choices, and the isolation of his laboratory.

In each round, the source sends system $A$ to Alice and system $B$ to Bob. Once Bob has secured his system, he privately chooses at random whether to generate a bit or to perform a test. In a generation round, he measures $B_1$ and records the outcome $b$. In a test round, he chooses $z\in\{0,1\}$ at random and measures $B_0$ followed by $C_z$ to estimate $Q_{BC}(b,c|0,z)$.

Alice announces her outcome $a$ in every round. In generation rounds, Bob keeps $b$ as a private bit if $a=1$ and uses it to estimate the spatial correlations if $a=-1$. Only after Alice’s announcement does Bob reveal the round type, the measurement settings, and the outcomes used for parameter estimation.

{\sloppy Define the heralding probability $p=\Pr(a=1)$, the spatial statistic $u_-=\sum_b b\, P_{AB}(-1,b|0,1)$, and the temporal correlation norm
\begin{equation}
r = \sqrt{\langle B_0 C_0\rangle_{\rm t}^2 + \langle B_0 C_1\rangle_{\rm t}^2}.
\end{equation}}
The observables $B_y$ and $C_z$ defined in Eq.~\eqref{eq:W} satisfy $[B_y,C_z]=0$, and the three Hermitian unitary operators $B_1$, $B_0C_0$, and $B_0C_1$ pairwise anticommute. As shown in Appendix~\ref{app:randomness}, the anticommutation relations imply that a data triple $D=(p,u_-,r)$ with $0<p\leq 1$ admits a compatible quantum realization under our trust assumptions if and only if
\begin{equation}
|u_-|\le 1-p, \qquad 0\le r \le p + \sqrt{(1-p)^2 - u_-^2}.
\label{eq:compat}
\end{equation}
For any compatible triple $D=(p,u_-,r)$, let $\mathcal{Q}(D)$ denote the set of all quantum realizations satisfying the above trust assumptions and reproducing $D$, allowing arbitrary source states, Alice’s strategies, and quantum extensions held by Eve. We define the worst-case guessing probability as the supremum over $\mathcal{Q}(D)$ of Eve’s optimal binary guessing probability $P_{\rm guess}(B_1|E,a=1)$. The following theorem gives an exact analytic formula.

\begin{theorem}\label{thm1}
For each compatible data triple $D=(p,u_-,r)$ with $p>0$, the worst-case guessing probability conditioned on $a=1$ is
\begin{equation}
\sup_{\mathcal{Q}(D)} P_{\rm guess}(B_1|E,a=1) = \frac{1}{2}\Bigl(1+\sqrt{1-\zeta_*^2}\Bigr),
\label{eq:guess}
\end{equation}
where $\zeta_* = \frac{1}{p}\max\bigl\{0,\ r-\sqrt{(1-p)^2-u_-^2}\bigr\}$.
\end{theorem}

Appendix~\ref{app:randomness} constructs, for each compatible triple, a quantum realization that saturates Eq.~\eqref{eq:guess}. Using the full behavior $\M$ further restricts the set of compatible quantum realizations, and thus can only strengthen the certification guarantee.

For a fixed quantum realization $\mathcal{R}$, conditioned on the heralding event $a=1$, the unpredictability of $B_1$ given Eve’s quantum side information is quantified by the conditional min-entropy $H_{\min}(B_1|E,a=1)_{\mathcal{R}} = -\log_2 P_{\rm guess}(B_1|E,a=1)_{\mathcal{R}}$. The min-entropy certified by the observed data $D$ is the worst-case value over all compatible quantum realizations:
\begin{equation}
H_{\min}^{\rm cert}(D) = \inf_{\mathcal{R}\in\mathcal{Q}(D)} H_{\min}(B_1|E,a=1)_{\mathcal{R}}.
\end{equation}
Applying this framework to the dephased-state behavior family reveals a striking separation between using spatial or temporal data alone and using both jointly.

\begin{theorem}\label{thm2}
For the behavior family $\M_v$ in Sec.~\ref{sec:dephased} with $0 < v \le 1/2$, the conditional min-entropies certified by spatial correlations and temporal correlations separately are all zero, while the joint data certify one full bit:
\begin{equation}\label{eq:jointentropy}
\begin{gathered}
H_{\min}^{\rm cert}(P_{AB},P_{AC}) = H_{\min}^{\rm cert}(Q_{BC},p) = 0, \\
H_{\min}^{\rm cert}\bigl(P_{A_0B_1},Q_{BC}\bigr) = 1,
\end{gathered}
\end{equation}
where $P_{A_0B_1}=P_{AB}(a,b|0,1)$ and $p=\Pr(a=1)$.
\end{theorem}

For $\M_v$, the measured values are $(p,u_-,r)=(v,1-v,v)$. The spatial statistic $u_-=1-p$ makes the $a=-1$ branch contribute nothing to either temporal correlator entering $r$. The measured norm $r=p$ then gives $\zeta_*=1$ in Theorem~\ref{thm1}. The resulting one-bit guarantee holds for all $0<v\le1$, including the interval $0<v\le\sqrt{2}-1$ where $\M_v$ admits a common zero-forward-communication classical model.

\begin{figure}
\centering
\includegraphics[width=0.76\linewidth]{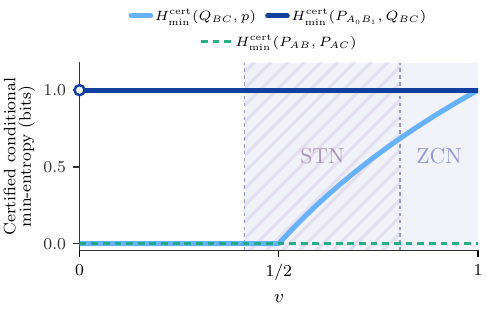}
\caption{Certified conditional min-entropy of the spatiotemporal behavior. The behavior exhibits ZCN when $v>\sqrt{2}-1$; it exhibits STN in the hatched subregion $\sqrt{2}-1<v\le(1+\sqrt{2})/3$. Unlike DI randomness certification~\cite{Pironio2010,ZhangPRL2020,Padovan2024,Padovan2026}, the present method does not require Bell-nonlocal correlations between Alice and Bob. It also differs from source-independent randomness certification~\cite{Cao2016,Liu2023}: when $0<v<1$, $Q_{BC}$ cannot certify one bit of private randomness without the bipartite correlation $P_{AB}$.
}
\label{Fig3}
\end{figure}

Figure~\ref{Fig3} compares this guarantee with what each data set alone can certify. For any $0<v\le1$, there exists an adversarial realization that simultaneously reproduces both spatial distributions and allows Eve to perfectly predict $B_1$ when $a=1$. Based on temporal data and $p=v$, the exact certified entropy is $H_{\min}^{\rm cert}(Q_{BC},p)=\max\{0,\log_2(2v)\}$. Appendix~\ref{app:randomness} gives the attack strategies and derives the certified entropy from temporal data and $p$, which vanishes for $0<v\leq 1/2$ and remains below one bit for all $0<v<1$.

\subsection{Security Against Sequential Attacks}
\label{sec:sequential}

Next, we extend the certification to a sequential implementation with $n$ rounds, without assuming independent and identically distributed (i.i.d.) rounds. In each round $i\in\{1,\dots,n\}$, the untrusted source, Alice’s device, and Eve may retain arbitrary quantum memory from previous rounds and adapt their behavior based on the full public record generated so far. On Bob's side, we retain the assumptions about Bob's trusted device and laboratory isolation from Sec.~\ref{sec:single}, and further assume that Bob carries no quantum memory across rounds and does not use retained outcomes to control later rounds.
%Note that the operational protocol relies on the causal order of the trusted receiver: Bob isolates his received system before Alice announces $a_i$ and before Bob chooses the round type. This differs from the spacelike event geometry used to introduce the correlation scenario in Sec.~\ref{sec:framework}.

In round $i$, let $a_i\in\{1,-1\}$ denote Alice’s outcome. Bob draws the round type $J_i\in\{\mathrm{G},\mathrm{T}_0,\mathrm{T}_1\}$ with probabilities
\begin{equation}
\Pr(J_i=\mathrm{G})=1-\gamma,\quad \Pr(J_i=\mathrm{T}_z)=\frac{\gamma}{2},
\end{equation}
where $0<\gamma<1$. If $J_i=\mathrm{G}$, Bob measures $B_1$, retains outcome $b_i$ when $a_i=1$, and publicly discloses $b_i$ when $a_i=-1$. If $J_i=\mathrm{T}_z$ ($z\in\{0,1\}$), he measures $B_0$ and $C_z$ sequentially and publicly discloses the test outcomes $(b_i,c_i)$. Thus, Bob’s retained classical output in round $i$ is
\begin{equation}
X_i =
\begin{cases}
b_i, & J_i=\mathrm{G} \text{ and } a_i=1,\\
\perp, & \text{otherwise},
\end{cases}
\end{equation}
while the public record $\mathsf{C}_i$ for round $i$ contains $J_i$, $a_i$, and all outcomes disclosed for parameter estimation (never any retained bit $b_i$). The full output string and public record are denoted by $X^n=(X_1,\dots,X_n)$ and $\mathsf{C}^n=(\mathsf{C}_1,\dots,\mathsf{C}_n)$, respectively.

To write the single-round entropy bound in an affine form compatible with generalized entropy accumulation (GEAT)~\cite{MetgerFawziSutterRenner2024}, we replace the nonlinear norm $r$ with a linear temporal statistic:
\begin{equation}\label{eq:seq-statistic}
s = -\frac{1}{\sqrt{2}}\bigl(\langle B_0 C_0\rangle_{\rm t}+\langle B_0 C_1\rangle_{\rm t}\bigr).
\end{equation}
For the honest behavior $\M_v$ generated by $\rho_v$, we have $s=r=v$, so $(p,u_-,s)$ takes the same numerical values as $(p,u_-,r)$. Fix a target parameter $0<v\le 1/2$, choose $\eta>(1-v)/v$, and let $\xi_0 := 1-\frac{1-v}{\eta v}\in(0,1)$. Define the linearized quantity
\begin{equation}
L_\eta := s - \frac{1}{2}(\eta(1-p-u_-)+\eta^{-1}(1-p+u_-))
\end{equation}
and the single-round entropy function $h(x) := -\log_2\frac{1+\sqrt{1-x^2}}{2}$. As derived in Appendix~\ref{app:sequential}, linearizing $h$ around $\xi_0$ yields the affine min-tradeoff function
\begin{equation}
F(p,u_-,s) := (1-\gamma)\bigl[p\, h(\xi_0) + h'(\xi_0)(L_\eta - p\xi_0)\bigr].
\label{eq:tradeoff}
\end{equation}
This function uniformly lower-bounds the single-round conditional von Neumann entropy $H(X_i|E_i\widetilde{E}_{i-1}) \ge F(p_i,u_{-,i},s_i)$ for all states entering round $i$. Here, $E_i$ collects all adversarial side information remaining after round $i$ (including the source, Alice’s device, Eve’s quantum memory, and the public record), $\widetilde{E}_{i-1}$ is an ancillary reference system that purifies the input state of round $i$, and $(p_i,u_{-,i},s_i)$ are the single-round expectation values conditioned on the previous public record $\mathsf{C}^{i-1}$.

Based on the public record $\mathsf{C}_i$ of round $i$, Bob computes bounded score variables
\begin{equation}
\begin{aligned}
P_i &= \frac{\mathbf{1}{\{J_i=\mathrm{G},\ a_i=1\}}}{1-\gamma}, \\
U_i &= \frac{b_i \mathbf{1}{\{J_i=\mathrm{G},\ a_i=-1\}}}{1-\gamma}, \\
T_i &= -\frac{\sqrt{2}}{\gamma}\, b_i c_i
\mathbf{1}{\{J_i\in\{\mathrm{T}_0,\mathrm{T}_1\}\}}.
\end{aligned}
\end{equation}
Each score is zero outside the event specified by its indicator function. Since $J_i$ is drawn privately and $[B_0,C_z]=0$, these variables are unbiased estimators of the conditional round statistics: $\mathbb{E}[P_i|\mathsf{C}^{i-1}]=p_i$, $\mathbb{E}[U_i|\mathsf{C}^{i-1}]=u_{-,i}$, and $\mathbb{E}[T_i|\mathsf{C}^{i-1}]=s_i$. For any probability distribution $q$ over the alphabet of $\mathsf{C}_i$, defining $F(q):=F(\mathbb{E}_q P_i, \mathbb{E}_q U_i, \mathbb{E}_q T_i)$ yields an affine min-tradeoff function in $q$.

In the GEAT formalism, round $i$ is described by a quantum channel $\mathcal{N}_i: E_{i-1}\to X_i \mathsf{C}_i E_i$. For a fixed acceptance threshold $h_{\rm acc}>0$, the protocol passes the test when the event
\begin{equation}
\Omega = \bigl\{F\bigl(\operatorname{freq}(\mathsf{C}^n)\bigr)\ge h_{\rm acc}\bigr\}
\end{equation}
occurs, where $\operatorname{freq}(\mathsf{C}^n)$ is the empirical frequency distribution of single-round public records. For any fixed smoothing parameter $\varepsilon\in(0,1)$ and lower bound on the acceptance probability $\Pr(\Omega)\ge\delta>0$, Theorem 4.3 of Ref.~\cite{MetgerFawziSutterRenner2024} gives the following smooth min-entropy bound~\cite{Renner2008}:
\begin{equation}
H_{\min}^\varepsilon(X^n|E_n,\mathsf{C}^n)_{\rho|\Omega} \ge n\, h_{\rm acc} - O(\sqrt{n}).
\label{eq:sequentialentropy}
\end{equation}

For the honest behavior $\M_v$, $(p,u_-,s)=(v,1-v,v)$, and the value of Eq.~\eqref{eq:tradeoff} is $F(v,1-v,v)=(1-\gamma)v\, h(\xi_0)>0$, which tends to $(1-\gamma)v$ as $\eta\to\infty$. For any acceptance threshold $0<h_{\rm acc}<F(v,1-v,v)$, the probability of passing the test tends to $1$ as $n$ grows. The public record specifies the retained positions, so deleting the $\perp$ symbols is reversible given that record. For the honest i.i.d. implementation, the number of retained bits divided by $n$ converges to $(1-\gamma)v$. Thus, by choosing $h_{\rm acc}$ sufficiently close to $F(v,1-v,v)$ from below, the certified asymptotic rate per retained bit can approach $h(\xi_0)$. This rate approaches one bit as $\eta$ increases, with $\eta$ held fixed in the limit $n\to\infty$.

\section{Private Randomness from ZCN Robustness}
\label{sec:zcn-randomness}

Within the same trusted-receiver framework, when Alice has only one measurement input and Bob’s early and late binary projective observables commute, i.e., $[B_y,C_z]=0$ for all $y,z\in\{0,1\}$, ZCN itself yields a general quantitative lower bound on private randomness. We follow the protocol of Sec.~\ref{sec:single} with two changes. In generation rounds, Bob retains the outcome of $B_1$ for both values of $a$. In test rounds, he estimates the full spatiotemporal behavior $\M$.

Averaging over Alice’s announcements, the unpredictability of $B_1$ is determined by the average guessing probability:
\begin{equation}
P_{\rm guess}(B_1|E,A) = \sum_{a=\pm 1} \Pr(A=a)\, P_{\rm guess}(B_1|E,A=a),
\end{equation}
and the corresponding conditional min-entropy is $H_{\min}(B_1|E,A)=-\log_2 P_{\rm guess}(B_1|E,A)$. Relating the ZCN robustness $\mathcal{N}_{\rm ST}(\M)$ from Sec.~\ref{sec:robustness} to the $B$–$C$ CHSH values of each branch, and applying the quantum CHSH guessing probability bound~\cite{Pironio2010,AcinMassarPironio2012}, yields the upper bound $\mathcal{N}_{\rm ST}(\M)\le\sqrt{2}-1$ and a direct lower bound on private randomness (Appendix~\ref{app:zcn-randomness}): for every compatible quantum realization of $\M$,
\begin{equation}
H_{\min}(B_1|E,A) \ge -\log_2 f\!\left(2+2\mathcal{N}_{\rm ST}(\M)\right),
\label{eq:ZCN-randomness}
\end{equation}
where $f(x)=\frac{1}{2}\bigl(1+\sqrt{2-x^2/4}\bigr)$. Since $f$ is strictly decreasing on $[2,2\sqrt{2}]$ and $f(2)=1$, any strictly positive ZCN robustness certifies non-zero private randomness averaged over Alice’s announcements under the above assumptions.

Positive ZCN robustness is sufficient but not necessary for private randomness under these assumptions. Over the entire range $0<v\le\sqrt{2}-1$, Proposition~\ref{prop:threshold} gives $\mathcal{N}_{\rm ST}(\M_v)=0$, but Theorem~\ref{thm2} certifies one full bit of randomness in the heralded protocol. Even when both branches are retained, the worst-case guessing probability over compatible realizations is $P_{\rm guess}(B_1|E,A)=1-v/2<1$, since the $a=1$ branch contributes one certified bit and the $a=-1$ branch is deterministic. If we drop the commutation assumption, however, ZCN can occur even when the generation observable has a deterministic outcome. To see this, replace $B_1$ with $\id$ in the two-qubit example of Sec.~\ref{sec:twoqubit}. The statistics at $(x,y,z)=(0,0,0)$ remain unchanged, so Eq.~\eqref{eq:triangle} is still violated, while $B_1$ always returns $+1$.

\section{Classical Models with Forward Communication}
\label{sec:forward}

In experiments with temporal ordering, a general causal classical description allows the earlier event $B$ to send classical information forward in time to the later event $C$~\cite{Fritz2010,Brierley2015,ChenEisert2024}. Thus, allowing unlimited forward communication defines the broadest class of causal classical models, excluding only retrocausal influences from $C$ to $B$ (as well as superluminal signaling between Alice and Bob). However, as shown below, even under this relaxed condition, quantum spatiotemporal behaviors may still resist classical simulation.

We generalize Eq.~\eqref{eq:H0} to classical models that allow transmission of at most $m$ bits of forward message $\mu\in\{0,1\}^m$ from $B$ to $C$:
\begin{equation}\label{eq:Hm}
P_{\rm hyp}^{(m)}(a,b,c,\mu|x,y,z) =\sum_\lambda q_\lambda P_A(a|x,\lambda)
P_B(b,\mu|y,\lambda)P_C(c|z,\mu,\lambda),
\end{equation}
where $q_\lambda\ge 0$, $\sum_\lambda q_\lambda=1$, the shared variable $\lambda$ is independent of the inputs, and all response functions are normalized probability distributions. Let $\CST{m}$ denote the set of behaviors $\M=\{P_{AB},P_{AC},Q_{BC}\}$ whose pairwise marginals satisfy
\begin{equation}
\begin{gathered}
\sum_{c,\mu}P_{\rm hyp}^{(m)}(a,b,c,\mu|x,y,z)=P_{AB}(a,b|x,y),\\
\sum_{b,\mu}P_{\rm hyp}^{(m)}(a,b,c,\mu|x,y,z)=P_{AC}(a,c|x,z),\\
\sum_{a,\mu}P_{\rm hyp}^{(m)}(a,b,c,\mu|x,y,z)=Q_{BC}(b,c|y,z),
\end{gathered}
\label{eq:forward-projections}
\end{equation}
for every value of the unused input. Once local randomness is absorbed into $\lambda$, forwarding the early input $y$ itself suffices to simulate any forward-message strategy; for a finite input alphabet $\mathcal{Y}$, this requires at most $\lceil\log_2|\mathcal{Y}|\rceil$ bits. Therefore, the model hierarchy collapses at $\CST{\lceil\log_2|\mathcal{Y}|\rceil}=\CST{\infty}$ (Appendix~\ref{app:forward}). For binary inputs, this yields the strict model hierarchy
\begin{equation}
\CST{0} \subsetneq \CST{1} = \CST{\infty}
\subsetneq \mathcal{C}_{\rm Bell},
\label{eq:hierarchy}
\end{equation}
where $\mathcal{C}_{\rm Bell}=\{\M : P_{AB},P_{AC}\in\mathcal{L}_{\rm Bell}\}$ is the set of behaviors with consistent marginals whose spatial components are each Bell-local~\cite{Bell1964}.

For binary input $y$, one bit of forward communication suffices to construct a classical model that reproduces the dephased-state behavior family $\M_v$ from Sec.~\ref{sec:dephased} for all $0\le v\le 1$ (Appendix~\ref{app:forward}). Hence, even within its ZCN and STN parameter regimes, $\M_v\in\CST{1}$, which establishes the first strict inclusion $\CST{0}\subsetneq\CST{1}$.

To prove the second strict inclusion $\CST{\infty}\subsetneq\mathcal{C}_{\rm Bell}$, let $S_{AC}=\langle A_0 C_0\rangle_{\rm s}+\langle A_0 C_1\rangle_{\rm s}+\langle A_1 C_0\rangle_{\rm s}-\langle A_1 C_1\rangle_{\rm s}$ denote the CHSH expression evaluated on $P_{AC}$. As shown in Appendix~\ref{app:forward}, all behaviors $\M\in\CST{\infty}$ satisfy the linear inequality
\begin{equation}\label{eq:Kbound}
K := \frac{S_{AC}-2}{4}+P_{AB}(-1,-1|0,0)  -\sum_{z=0}^{1} Q_{BC}(-1,-1|0,z) \le 0.
\end{equation}

\begin{figure}
\centering
\includegraphics[width=0.64\linewidth]{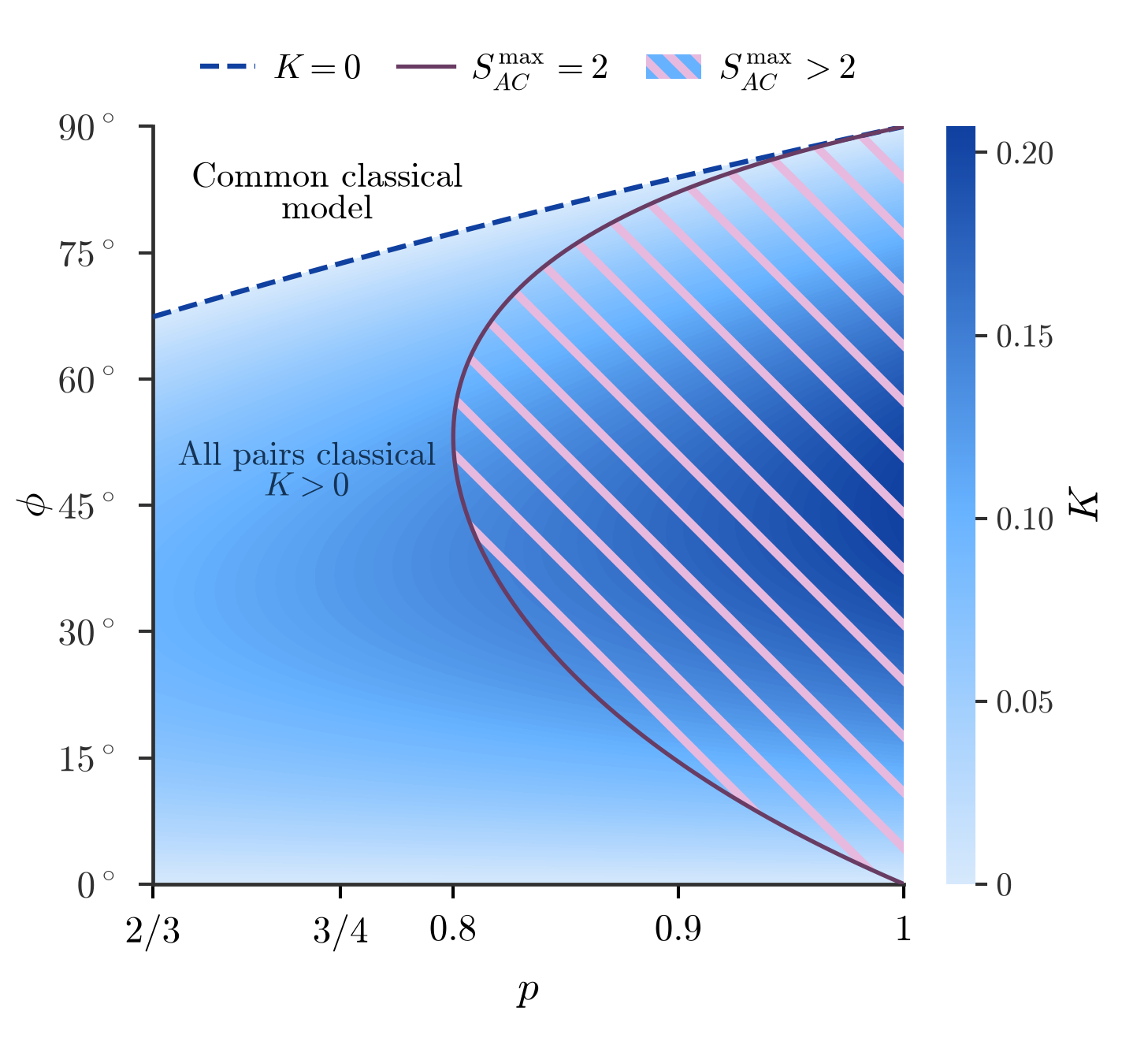}
\caption{Violation of the forward-communication bound $K\le 0$ by the generalized $W$-state family in Eq.~\eqref{eq:Wfamily}. The blue color scale shows the value of $K$ over the entire $K>0$ region. The purple hatched area marks the region where $P_{AC}$ also violates the CHSH inequality. In the unhatched blue region, all three pairwise behaviors are individually classical. The dashed line marks $K=0$, and the solid line marks $S_{AC}^{\rm max}=2$.}
\label{Fig4}
\end{figure}

Now consider the generalized three-qubit $W$-state family
\begin{equation}
|\Psi_p\rangle = \sqrt{\frac{p}{2}}\bigl(|001\rangle+|100\rangle\bigr) + \sqrt{1-p}\,|010\rangle, \qquad \frac{2}{3}\le p\le 1,
\label{eq:Wfamily}
\end{equation}
where Alice holds the first qubit and Bob holds the remaining two; the standard $W$ state is recovered at $p=2/3$. Choose the following binary projective observables
\begin{equation}
\begin{gathered}
A_0=-Z,\quad A_1=X,\quad B_0=Z\otimes\id,\quad B_1=X\otimes\id,\\
C_z=\id\otimes\bigl(\cos\phi\, Z+(-1)^z\sin\phi\, X\bigr),
\end{gathered}
\label{eq:Wobs}
\end{equation}
with $0\le\phi\le\pi/2$. Since $[B_y,C_z]=0$, for any fixed setting triple $(x,y,z)$ the three outcomes admit a joint Born distribution whose pairwise marginals are the observed distributions. Evaluating the witness~\eqref{eq:Kbound} gives (Appendix~\ref{app:forward})
\begin{equation}
K(p,\phi) = \frac{1}{2}\bigl(\cos\phi + p\sin\phi - 1\bigr),
\label{eq:W-K}
\end{equation}
which is strictly positive over a wide parameter region. Meanwhile, all three pairwise behaviors satisfy the no-signaling condition, and the maximum absolute values of their CHSH expressions are
\begin{equation}
\begin{aligned}
S_{AB}^{\rm max} &= 1-p+\sqrt{2p(1-p)}, \\
S_{BC}^{\rm max} &= 2\bigl[(1-p)\cos\phi+\sqrt{2p(1-p)}\sin\phi\bigr], \\
S_{AC}^{\rm max} &= 2\bigl[(2p-1)\cos\phi+p\sin\phi\bigr].
\end{aligned}
\end{equation}
Over the whole range $\frac{2}{3}\le p\le 1$ and $0\le\phi\le\frac{\pi}{2}$, we have $S_{AB}^{\rm max}\le 1$ and $S_{BC}^{\rm max}\le 2\sqrt{1-p^2}<2$, so by Fine’s theorem~\cite{Fine1982}, $P_{AB}$ and $Q_{BC}$ always admit classical models. The remaining spatial behavior $P_{AC}$ is Bell-local when $S_{AC}^{\rm max}\le 2$. In the unhatched blue region of Fig.~\ref{Fig4}, $K(p,\phi)>0$ while all three pairwise behaviors individually admit classical models. In this region, a common classical description cannot be restored even with unlimited forward communication from $B$ to $C$, which proves $\CST{\infty}\subsetneq\mathcal{C}_{\rm Bell}$.

\section{Discussion}
\label{sec:discussion}

We have shown that the joint use of spatial and temporal data reveals two distinct types of constraints on admissible explanations. The nonclassicality result rules out a common zero-forward-communication classical model, even when both the spatial and temporal behaviors individually admit classical descriptions. In contrast, the randomness result constrains the quantum realizations compatible with the observed statistics. For the case where Alice has only one input and early and late observables commute, the robustness bound~\eqref{eq:ZCN-randomness} makes ZCN a sufficient condition for the existence of private randomness. The existence of a classical model for the observed behavior does not imply that Eve can predict its output in a quantum realization obeying the trusted-observable constraints. As illustrated in Fig.~\ref{Fig3}, the construction exhibits both ZCN and a certification advantage over using each type of data alone. This work focuses on the minimal spatiotemporal scenario. Adding more parties or measurement times may reveal new forms of spatiotemporal nonclassicality and provide new methods for certifying private randomness.

One potential application is to provide a trusted-receiver mode of operation for network randomness generation when observed spatial data are insufficient to support Bell-inequality-based certification~\cite{Liu2018DIQRNG,Liu2021DI,Kavuri2025DI}. Local temporal tests can supplement insufficient spatial data to achieve certification. Another potential application is source-independent quantum random number generation~\cite{Cao2016,Drahi2020SIQRNG,Lin2022SIQRNG,Du2025SIQRNG}. When data from trusted measurements alone are insufficient for certification, the receiver can supplement them with public announcement information from a remote terminal. Practical performance evaluation requires estimating the certifiable entropy under realistic measurement error levels and finite data sets.

\begin{acknowledgments}
The authors gratefully acknowledge support from the National Natural Science Foundation of China (Grant Nos. 62671521 and 62601664), the Sichuan Science and Technology Program (Grant No. 2026QYTQ0002), and the Fundamental Research Funds for the Central Universities (Grant No. 2682026CX168).
The authors declare no competing interests.
\end{acknowledgments}

\section*{Data availability statement}
No experimental data were generated or analyzed in this theoretical study. The formulas and tables in this paper give the probability distributions and witness values plotted in Figs.~\ref{Fig3} and~\ref{Fig4}.

\appendix

\section{Reconstruction and Classical Witnesses}
\label{app:classical}

\subsection{Reconstruction of Temporal Behaviors}

For fixed $y$, let $\Pi_b=\Pi^B_{b|y}$. The identity
\begin{equation}
\Pi_+ C_z \Pi_+ - \Pi_- C_z \Pi_- = \tfrac12 \{B_y,C_z\}
\end{equation}
follows by expanding $\Pi_\pm=(\id\pm B_y)/2$. Taking the expectation value in $\rho_B$ and using the cyclic property of the trace yields the weighted sum of sequential probabilities in Sec.~\ref{sec:scenario}. Similarly, expanding the anticommutator of $\Pi^B_{b|y}$ and $\Pi^C_{c|z}$ yields the binary moment formula~\eqref{eq:temporal-moments}. Hence, $Q_{BC}$ can be inferred solely from separate measurements of $B_y$, separate measurements of $C_z$, and the average value of $bc$ obtained in experimental rounds with consecutive Lüders measurements. When $[B_y,C_z]=0$, each sequential measurement effect $\Pi_b \Pi^C_{c|z} \Pi_b$ equals $\Pi_b \Pi^C_{c|z}$, so the observed joint frequencies directly estimate $Q_{BC}$.

\subsection{The Classical Polytope and Its Witnesses}
\label{subsec:polytope}

Given the response-function model~\eqref{eq:H0}, conditioned on $\lambda$, an outcome is assigned to every possible setting deterministically. The resulting probability distribution is
\begin{equation}
\begin{split}
P_{\rm st}(\bm\alpha,\bm\beta,\bm\gamma)
&=\sum_\lambda q_\lambda \prod_x P_A(\alpha_x|x,\lambda) \prod_y P_B(\beta_y|y,\lambda)
\prod_z P_C(\gamma_z|z,\lambda).
\end{split}
\label{eq:sm-globalfromH}
\end{equation}
Here $\boldsymbol{\alpha}=(\alpha_0,\alpha_1)$, $\boldsymbol{\beta}=(\beta_0,\beta_1)$, and $\boldsymbol{\gamma}=(\gamma_0,\gamma_1)$.

Conversely, any joint probability distribution $P_{\rm st}(\alpha_0,\alpha_1,\beta_0,\beta_1,\gamma_0,\gamma_1)$ defines a valid hidden-variable model by taking the full assignment $\lambda=(\alpha_0,\alpha_1,\beta_0,\beta_1,\gamma_0,\gamma_1)$ as the shared hidden variable and choosing deterministic response functions $P_A(a|x,\lambda)=\delta_{a,\alpha_x}$, $P_B(b|y,\lambda)=\delta_{b,\beta_y}$, and $P_C(c|z,\lambda)=\delta_{c,\gamma_z}$. Therefore, the existence of a hidden-variable model is equivalent to the existence of a joint distribution over all assigned outcomes. This establishes the equivalence between response-function models and a common joint distribution over counterfactual outcomes~\cite{Fine1982}.

\begin{proposition}\label{prop:polytope}
A normalized behavior with consistent marginals belongs to $\CST{0}$ if and only if
\begin{align}\label{S12}
\langle g \rangle
\le
\max_{\substack{
\alpha_0,\alpha_1,\beta_0,\beta_1,\gamma_0,\gamma_1=\pm1
}}
g(\boldsymbol{\alpha},\boldsymbol{\beta},\boldsymbol{\gamma})
\end{align}
for every real polynomial $g(\boldsymbol{\alpha},\boldsymbol{\beta},\boldsymbol{\gamma})$ of degree at most two that contains no terms of the form $\alpha_0\alpha_1$, $\beta_0\beta_1$, or $\gamma_0\gamma_1$. Here $\langle g\rangle$ denotes the expectation value of $g$ computed from the observed statistics. For example, $g=\alpha_1\beta_0+\alpha_0+\beta_0\gamma_1$ corresponds to $\langle g\rangle=\langle A_1B_0\rangle+\langle A_0\rangle+\langle B_0C_1\rangle_{\rm t}$.
\end{proposition}
\begin{proof}
For a spatiotemporal behavior $\M\in\CST{0}$, there exists a joint probability distribution $P_{\rm st}(\boldsymbol{\alpha},\boldsymbol{\beta},\boldsymbol{\gamma})$ whose marginals reproduce all observed pairwise statistics. The expectation value of $g$ can be written as
\begin{align}
\langle g \rangle
=
\sum_{\boldsymbol{\alpha},\boldsymbol{\beta},\boldsymbol{\gamma}}
P_{\rm st}(\boldsymbol{\alpha},\boldsymbol{\beta},\boldsymbol{\gamma})
g(\boldsymbol{\alpha},\boldsymbol{\beta},\boldsymbol{\gamma}).
\end{align}
Since $P_{\rm st}$ assigns probabilities to deterministic assignments, $\langle g\rangle$ is a convex combination of the values taken by $g$ at the deterministic assignments. Therefore,
\begin{align}
\langle g \rangle
\le
\max_{\boldsymbol{\alpha},\boldsymbol{\beta},\boldsymbol{\gamma}}
g(\boldsymbol{\alpha},\boldsymbol{\beta},\boldsymbol{\gamma})
\end{align}
which proves necessity of inequality~\eqref{S12}.

Conversely, if $\M\notin\CST{0}$, the separating hyperplane theorem yields a linear functional $L$ such that
\begin{align}
L(\M)>\max_{\M'\in\CST{0}}L(\M').
\end{align}
For binary outcomes, normalization and marginal consistency allow every pairwise probability to be expressed in terms of single-observable expectation values and two-point correlation functions:
\begin{align}
P_{AB}(a,b|x,y)
=
\frac14 \left(
1+a\langle A_x\rangle+b\langle B_y\rangle
+ab\langle A_x B_y\rangle_{\rm s}\right).
\end{align}
Analogous expressions hold for $P_{AC}$ and $Q_{BC}$. Hence, $L(\M)$ is a linear combination of a constant term, $\langle A_x\rangle$, $\langle B_y\rangle$, $\langle C_z\rangle$, $\langle A_x B_y\rangle_{\rm s}$, $\langle A_x C_z\rangle_{\rm s}$, and $\langle B_y C_z\rangle_{\rm t}$. Replacing these terms with deterministic assignments yields a polynomial $g(\boldsymbol{\alpha},\boldsymbol{\beta},\boldsymbol{\gamma})$ of degree at most two with no $\alpha_0\alpha_1$, $\beta_0\beta_1$, or $\gamma_0\gamma_1$ terms. By construction, $L(\M)=\langle g\rangle$.

Moreover, the maximum of the linear functional over $\CST{0}$ is attained at some deterministic vertex. Therefore,
\begin{align}
\langle g \rangle >
\max_{\boldsymbol{\alpha},\boldsymbol{\beta},\boldsymbol{\gamma}}
g(\boldsymbol{\alpha},\boldsymbol{\beta},\boldsymbol{\gamma})
\end{align}
which violates inequality~\eqref{S12}. Hence, any behavior satisfying all such inequalities belongs to $\CST{0}$.
\end{proof}

We next present the ZCN witness used in the main text. Let
\begin{equation}\label{eq:sm-g}
g(\boldsymbol{\alpha},\boldsymbol{\beta},\boldsymbol{\gamma})
=\alpha_0+(1-\alpha_0)\beta_1-\beta_0(\gamma_0+\gamma_1)+(1-\alpha_0-\beta_1)(\gamma_0-\gamma_1).
\end{equation}
If $\gamma_0=\gamma_1$, then $g\le \alpha_0+\beta_1-\alpha_0\beta_1+2\le3$. If $\gamma_0=-\gamma_1$, then $g\le \alpha_0+\beta_1-\alpha_0\beta_1+2|1-\alpha_0-\beta_1|=3$. The expectation value of $g$ is the left-hand side of Eq.~\eqref{eq:witness}, so its classical bound is $3$.

For any three binary outcomes, $ab+ac-bc$ equals either $1$ or $-3$, so averaging over the joint distribution at fixed settings yields Eq.~\eqref{eq:triangle}.

\section{Classicality Threshold and Robustness}
\label{app:dephased}

\subsection{Invariance Under Dephasing}
\label{sec:dephasing}

The local dephasing channel in Sec.~\ref{sec:dephased} acts on the three off-diagonal qubit factors, multiplying each by $\kappa$. Therefore, the dephased state is
\begin{align}
\rho_{v,\kappa}
&=\rho_v+\kappa^3\sqrt{v(1-v)}
\bigl(|0,0\rangle\!\langle1,3|+\mathrm{H.c.}\bigr).
\end{align}
Each spatial probability involves Alice’s projector $\Pi^A_{a|x}=\tfrac12(\id+aZ)$. For example, since $\langle1|\Pi^A_{a|x}|0\rangle=0$,
\begin{gather}
\Tr\!\left[
\left(\Pi^A_{a|x}\otimes\Pi^B_{b|y}\right)
|0,0\rangle\!\langle1,3|
\right]
=\langle1|\Pi^A_{a|x}|0\rangle
\langle3|\Pi^B_{b|y}|0\rangle=0,\\
\Tr\!\left[
\left(\Pi^A_{a|x}\otimes\Pi^C_{c|z}\right)
|0,0\rangle\!\langle1,3|
\right]
=\langle1|\Pi^A_{a|x}|0\rangle
\langle3|\Pi^C_{c|z}|0\rangle=0.
\end{gather}
The contributions of the conjugate terms also vanish, and both terms disappear when taking the partial trace over Alice’s system, so $Q_{BC}$ is independent of $\kappa$.

\subsection{Spatial and Temporal Statistics}
\label{subsec:spatiotemporal-statistics}

We now compute the probabilities corresponding to the quantum state~\eqref{eq:rhov} and measurements~\eqref{eq:W}. Evaluating the Born probabilities and Eq.~\eqref{eq:temporal-moments} gives
\begin{align}
P_{AB}(a,b|x,y)
&=\frac14\bigl[1+a(2v-1)+by(1-a)(1-v)\bigr],
\label{eq:sm-PAB}
\end{align}
\begin{equation}\label{eq:sm-PAC}
P_{AC}(a,c|x,z)
=\frac14\biggl[1+a(2v-1)  +\frac{c(-1)^z(1-a)(1-v)}{\sqrt{2}}\biggr],
\end{equation}
\begin{equation}\label{eq:sm-QBC}
\begin{aligned}
Q_{BC}(b,c|y,z)
&=\frac14\biggl[1+by(1-v)+\frac{c(-1)^z(1-v)}{\sqrt{2}}\\
&\qquad +\frac{bc}{\sqrt{2}}\bigl(-(1-y)v+(-1)^z y(1-2v)\bigr)
\biggr].
\end{aligned}
\end{equation}
The corresponding moments are
\begin{gather}
\begin{gathered}
\langle A_x\rangle=2v-1,\quad \langle B_0\rangle=0,\quad
\langle B_1\rangle=1-v,\quad \langle C_z\rangle=(-1)^z(1-v)/\sqrt{2},
\end{gathered}
\label{eq:sm-means}\\
E_{AB}=\begin{pmatrix}0&v-1\\0&v-1\end{pmatrix},\quad
E_{AC}=\frac{1}{\sqrt{2}}\begin{pmatrix}v-1&1-v\\v-1&1-v\end{pmatrix},\quad E_{BC}=\frac{1}{\sqrt{2}}\begin{pmatrix}-v&-v\\1-2v&2v-1\end{pmatrix},
\label{eq:sm-correlators}
\end{gather}
where $(E_{AB})_{xy}=\langle A_x B_y\rangle_{\rm s}$, and $E_{AC}$ and $E_{BC}$ are defined analogously.

Substituting these moments into Eq.~\eqref{eq:witness} yields $1+\sqrt{2}(1+v)$.

\subsection{Proof of Proposition~\ref{prop:threshold}}

\begin{proof}
From the witness value, $\M_v\notin\CST{0}$ when $v>\sqrt{2}-1$. To prove the converse direction, we construct non-negative joint distributions $P_{\rm st}^{(v)}$ that reproduce all three observed pairwise behaviors for $0\le v\le\sqrt{2}-1$. Let $v_c=\sqrt{2}-1$. Since the observed probabilities depend affinely on $v$, it suffices to construct classical completions at $v=0$ and $v=v_c$. We use a single assigned outcome $a$ for Alice and set $\alpha_0=\alpha_1=a$. Thus, a joint distribution over $(a,\beta_0,\beta_1,\gamma_0,\gamma_1)$ induces a joint distribution over all six assigned outcomes in the model of Sec.~\ref{sec:zerocomm}.

At $v=0$, define
\begin{equation}
P_{\rm st}^{(0)}(a,\beta_0,\beta_1,\gamma_0,\gamma_1)
=\frac18\,\delta_{a,-1}\delta_{\beta_1,1} \times
\left(1+\frac{\gamma_0}{\sqrt{2}}\right)
\left(1-\frac{\gamma_1}{\sqrt{2}}\right).
\end{equation}
This distribution is non-negative and normalized. It assigns $a=-1$ and $\beta_1=1$, leaves $\beta_0$ unbiased, and makes the two late outcomes independent with means $\mathbb{E}_0[\gamma_0]=\frac{1}{\sqrt{2}}$ and $\mathbb{E}_0[\gamma_1]=-\frac{1}{\sqrt{2}}$, respectively. Therefore, its pairwise marginals reproduce Eqs.~\eqref{eq:sm-PAB}–\eqref{eq:sm-QBC} at $v=0$.

Define $w_1=\frac{1}{2}(\sqrt{2}-1)$, $w_2=\frac{3}{2}-\sqrt{2}$, $w_3=\frac{1}{8}(2-\sqrt{2})$, $w_4=\frac{1}{8}(3\sqrt{2}-4)$. At $v=v_c$, the distribution $P_{\rm st}^{(v_c)}$ is shown in Table~\ref{tab:classical}.
\begin{table}
\caption{Joint distribution $P_{\rm st}^{(v)}$ at $v_c=\sqrt{2}-1$. Only non-zero entries are listed; signs denote $\pm1$.}
\label{tab:classical}
\centering
\begin{tabular}{@{}cccccc@{}}
\toprule
$a$ & $\beta_0$ & $\beta_1$ & $\gamma_0$ & $\gamma_1$ & $P_{\rm st}^{(v)}$ \\
\midrule
$-$ & $-$ & $+$ & $+$ & $-$ & $w_1$ \\
$-$ & $-$ & $+$ & $+$ & $+$ & $w_2$ \\
$-$ & $+$ & $+$ & $-$ & $-$ & $w_2$ \\
$-$ & $+$ & $+$ & $+$ & $-$ & $w_1$ \\
$+$ & $-$ & $-$ & $+$ & $-$ & $w_3$ \\
$+$ & $-$ & $-$ & $+$ & $+$ & $w_4$ \\
$+$ & $-$ & $+$ & $-$ & $+$ & $w_3$ \\
$+$ & $-$ & $+$ & $+$ & $+$ & $w_4$ \\
$+$ & $+$ & $-$ & $-$ & $-$ & $w_4$ \\
$+$ & $+$ & $-$ & $+$ & $-$ & $w_3$ \\
$+$ & $+$ & $+$ & $-$ & $-$ & $w_4$ \\
$+$ & $+$ & $+$ & $-$ & $+$ & $w_3$ \\
\bottomrule
\end{tabular}
\end{table}
Note that all four weights are positive and $2w_1+2w_2+4w_3+4w_4=1$, so $P_{\rm st}^{(v_c)}$ is a valid probability distribution. For any $x,y,z\in\{0,1\}$, direct summation gives
\begin{align}
\begin{gathered}
\mathbb{E}_{v_c}[\alpha_x]
=2v_c-1,\quad \mathbb{E}_{v_c}[\beta_y]
=y(1-v_c),\quad \mathbb{E}_{v_c}[\gamma_z]
=\frac{(-1)^z(1-v_c)}{\sqrt{2}},\\
\mathbb{E}_{v_c}[\alpha_x\beta_y]
=-y(1-v_c),\\
\mathbb{E}_{v_c}[\alpha_x\gamma_z]
=-\frac{(-1)^z(1-v_c)}{\sqrt{2}},\\
\mathbb{E}_{v_c}[\beta_y\gamma_z]
=
\frac{-(1-y)v_c+(-1)^z y(1-2v_c)}{\sqrt{2}}.
\end{gathered}
\end{align}
These are exactly the single-observable means and pairwise correlation functions in Eqs.~\eqref{eq:sm-means} and~\eqref{eq:sm-correlators} at $v=v_c$. Since a normalized distribution of two binary variables is determined by its two means and correlation function, $P_{\rm st}^{(v_c)}$ reproduces each pairwise probability in Eqs.~\eqref{eq:sm-PAB}–\eqref{eq:sm-QBC}.

For any $0\le v\le v_c$, define $P_{\rm st}^{(v)}
=\big(1-\tfrac{v}{v_c}\big)P_{\rm st}^{(0)}
+\tfrac{v}{v_c}P_{\rm st}^{(v_c)}$, which is a non-negative, normalized joint distribution. Taking marginals is a linear operation and the target behaviors depend affinely on $v$, so these marginals reproduce $\M_v$. By the equivalence in Appendix~\ref{app:classical}, $\M_v\in\CST{0}$ for $0\le v\le v_c$.
\end{proof}

\subsection{Strong Classicality of the Temporal Behavior}

A temporal behavior is strongly classical if $[B_y,C_z]=0$ for all $y,z$ and there exists a non-negative joint probability distribution $P_{\rm t}(\beta_0,\beta_1,\gamma_0,\gamma_1)$ such that
\begin{align}
\sum_{\boldsymbol{\beta}:\beta_y=b}\sum_{\boldsymbol{\gamma}:\gamma_z=c} P_{\rm t}(\boldsymbol{\beta},\boldsymbol{\gamma}) = Q_{BC}(b,c|y,z),
\end{align}
for all $b,c,y,z$.

In this subsection we explicitly construct temporal joint probability distributions for $0\le v\le v_*=\tfrac13(1+\sqrt{2})$. Specifically, at $v=0$, one such distribution is given by
\begin{align}
P_{\rm t}^{(0)}(\bm\beta,\bm\gamma)
=\frac18\delta_{\beta_1,1}\Big(1+\frac{1}{\sqrt{2}}\gamma_0\Big)\Big(1-\frac{1}{\sqrt{2}}\gamma_1\Big).
\label{eq:sm-Pt0}
\end{align}
At $v=v_*$, use the distribution in Table~\ref{tab:temporal}. All intermediate values are obtained by convex interpolation. Since the observed probabilities depend affinely on $v$,
\begin{align}
P_{\rm t}^{(v)}
=\Big(1-\frac{v}{v_*}\Big)P_{\rm t}^{(0)}
+\frac{v}{v_*}P_{\rm t}^{(v_*)}
\label{eq:sm-Ptv}
\end{align}
reproduces each temporal behavior $Q_{BC}(b,c|y,z)$~\eqref{eq:sm-QBC} over the entire interval $0\le v\le v_*=(1+\sqrt{2})/3$.

\begin{table}
\caption{Temporal joint distribution at $v_*=(1+\sqrt{2})/3$. Only non-zero entries are listed; signs denote $\pm1$.}
\label{tab:temporal}
\centering
\begin{tabular}{@{}ccccc@{}}
\toprule
$\beta_0$ & $\beta_1$ & $\gamma_0$ & $\gamma_1$ & $P_{\rm t}^{(v_*)}$ \\
\midrule
$+$ & $+$ & $-$ & $+$ & $(2-\sqrt{2})/8$ \\
$+$ & $+$ & $-$ & $-$ & $(4+\sqrt{2})/24$ \\
$+$ & $-$ & $+$ & $-$ & $(2+\sqrt{2})/24$ \\
$+$ & $-$ & $-$ & $-$ & $\sqrt{2}/24$ \\
$-$ & $+$ & $+$ & $+$ & $(4+\sqrt{2})/24$ \\
$-$ & $+$ & $-$ & $+$ & $(2-\sqrt{2})/8$ \\
$-$ & $-$ & $+$ & $+$ & $\sqrt{2}/24$ \\
$-$ & $-$ & $+$ & $-$ & $(2+\sqrt{2})/24$ \\
\bottomrule
\end{tabular}
\end{table}

This interval is maximal: the temporal correlation functions violate the CHSH inequality when $v>v_*$. The maximum absolute value of the CHSH expression is $\sqrt{2}\max\{1-v,|1-3v|\}$, which exceeds $2$ if and only if $v>v_*$. Combined with the commutativity of early and late measurements on Bob’s system, Eq.~\eqref{eq:sm-Ptv} establishes the strongly classical temporal behavior used in the main text.

\subsection{Robustness of ZCN}
\label{sec:sm-resource}

For the robustness defined in Eq.~\eqref{eq:robustness}, admissible decompositions exist throughout the entire affine space of normalized behaviors with consistent marginals. Since the deterministic assignments in $\CST{0}$ span the affine space of pairwise statistics with consistent marginals, the minimum is finite on this space. Pick a point in the relative interior of the classical polytope. Note that any direction in its affine hull can be scaled so that a sufficiently short displacement along that direction still lies inside the polytope. Given a finite feasible decomposition, the minimizing sequence can be restricted to a bounded interval of $r$. Compactness of $\CST{0}$ guarantees that the minimum is attained. It follows immediately that $\mathcal{N}_{\rm ST}(\M)=0$ if and only if $\M\in\CST{0}$.

To prove convexity, let $\M=(1+r)\M_1-r\M_2$, $\M'=(1+r')\M_1'-r'\M_2'$ be optimal decompositions, so that $r=\mathcal{N}_{\rm ST}(\M)$ and $r'=\mathcal{N}_{\rm ST}(\M')$. For $0\le\theta\le1$, define $R=\theta r+(1-\theta)r'$. If $R=0$, the mixed behavior is classical by convexity of $\CST{0}$. For $R>0$, we have
\begin{align}
\theta\M+(1-\theta)\M' = (1+R)\widetilde{\M}_1 - R\widetilde{\M}_2,
\end{align}
where $\widetilde{\M}_1= \frac{1}{1+R}\big( \theta(1+r)\M_1+(1-\theta)(1+r')\M_1' \big)$ and $\widetilde{\M}_2=\frac{1}{R}\big( \theta r \M_2+(1-\theta)r' \M_2' \big)$. Both $\widetilde{\M}_1$ and $\widetilde{\M}_2$ belong to $\CST{0}$ because they are convex combinations of classical behaviors. Therefore
\begin{equation}
\mathcal{N}_{\rm ST}\!\left(\theta\M+(1-\theta)\M'\right)
\le \theta r+(1-\theta)r'.
\label{eq:sm-convexity}
\end{equation}

Finally, let $\Lambda$ be an affine map that sends $\CST{0}$ to itself. Applying it to an optimal decomposition yields $\Lambda(\M)=(1+r)\Lambda(\M_1)-r\Lambda(\M_2)$, where both images are classical behaviors. Hence
\begin{align}
\mathcal{N}_{\rm ST}(\Lambda(\M))\le\mathcal{N}_{\rm ST}(\M).
\label{eq:sm-monotonicity}
\end{align}

\section{Proof of Proposition~\ref{prop:dimension}}
\label{app:dimension}

When $\dim\mathcal{H}_B$ is at most three, $[B_y,C_z]=0$ implies either $[B_0,B_1]=0$ or $[C_0,C_1]=0$. Assuming $[B_0,B_1]\neq0$, we prove below that $[C_0,C_1]=0$. Since $[B_0,B_1]\neq0$, we have $B_0,B_1\neq\pm\id$. In two or three dimensions, a non-trivial binary projective observable has a rank-one spectral projector. Denoting its projector by $|u_y\rangle\!\langle u_y|$, we have
\begin{align}
B_y=\pm\bigl(|u_y\rangle\!\langle u_y|
-(\id-|u_y\rangle\!\langle u_y|)\bigr)
=\pm\bigl(2|u_y\rangle\!\langle u_y|-\id\bigr).
\end{align}
Then the condition $[B_0,B_1]\neq0$ implies $0<|\langle u_0|u_1\rangle|<1$. Since $[B_y,C_z]=0$, both $|u_0\rangle$ and $|u_1\rangle$ are eigenvectors of each $C_z$. Eigenvectors of a Hermitian operator corresponding to different eigenvalues are mutually orthogonal. Therefore, the non-orthogonal vectors $|u_0\rangle$ and $|u_1\rangle$ share the same eigenvalue for each $C_z$. It follows that $S=\operatorname{span}\{|u_0\rangle,|u_1\rangle\}$ and $S^\perp$ form a common eigenbasis decomposition for both $C_0$ and $C_1$, implying $[C_0,C_1]=0$.

We now construct a classical model for every quantum realization with $\dim\mathcal{H}_B\le 3$ and a separable state. Suppose first that $[C_0,C_1]=0$. Let the separable source be $\rho=\sum_\lambda q_\lambda \rho_A^\lambda\otimes\rho_B^\lambda$. Define the late-time joint output projectors $\Pi^C_{\bm\gamma}=\prod_{z=0,1}\Pi^C_{\gamma_z|z}$ and $p_\lambda(\bm\gamma)=\Tr(\rho_B^\lambda \Pi^C_{\bm\gamma})$. For $p_\lambda(\bm\gamma)>0$, let $p_\lambda(\beta_y|\bm\gamma)=\frac{1}{p_\lambda(\bm\gamma)}\Tr\big[\rho_B^\lambda \Pi^C_{\bm\gamma} \Pi^B_{\beta_y|y}\big]$ (the numerator is non-negative because $\Pi^C_{\bm\gamma}$ and $\Pi^B_{\beta_y|y}$ commute, so their product is a projector); when $p_\lambda(\bm\gamma)=0$, these conditional probabilities may be chosen arbitrarily.

Define
\begin{align}
P_{\rm t}^{(\lambda)}(\bm\beta,\bm\gamma)
=
p_\lambda(\bm\gamma)
\prod_{y=0,1} p_\lambda(\beta_y|\bm\gamma).
\label{eq:sm-blockdistribution}
\end{align}
When $p_\lambda(\bm\gamma)=0$, all corresponding joint probabilities vanish, so the arbitrarily chosen conditional probabilities do not affect any marginals. This is a non-negative, normalized distribution. Since each $B_y$ commutes with each $C_z$, its $(\beta_y,\gamma_z)$ marginal is
\begin{equation}\label{eq:sm-algebramarginal}
\sum_{\substack{\bm\beta,\bm\gamma:\\ \beta_y=b,\ \gamma_z=c}}
P_{\rm t}^{(\lambda)}(\bm\beta,\bm\gamma)
=\sum_{\bm\gamma:\gamma_z=c}
\Tr(\rho_B^\lambda \Pi^C_{\bm\gamma} \Pi^B_{b|y})=\Tr(\rho_B^\lambda \Pi^B_{b|y} \Pi^C_{c|z}).
\end{equation}
If instead $[B_0,B_1]=0$, the same construction works with the early and late measurement families swapped. In either case, define a non-negative joint distribution as follows:
\begin{align}
P_{\rm st}(\bm\alpha,\bm\beta,\bm\gamma)
=
\sum_\lambda q_\lambda
\left[
\prod_{x=0,1}
\Tr(\rho_A^\lambda \Pi^A_{\alpha_x|x})
\right]
P_{\rm t}^{(\lambda)}(\bm\beta,\bm\gamma).
\label{eq:sm-dimglobal}
\end{align}
Its $AB$, $AC$, and $BC$ marginals are exactly the observed statistics. Hence, $\M\in\CST{0}$.

This proves that ZCN cannot occur when the shared state is separable, $[B_y,C_z]=0$ for all $y,z$, and $\dim\mathcal{H}_B\le3$. The four-dimensional construction in Sec.~\ref{sec:dephased} achieves this lower bound, demonstrating minimality of the dimension under the stated assumptions.

\section{Single-Round Randomness and Optimal Attacks}
\label{app:randomness}

\subsection{Anticommutativity and Guessing Probability}

Let $\mathcal{I}_a$ be the map corresponding to outcome $a$ of Alice’s quantum instrument, with retained output $A'$. Let $E_0$ be Eve’s initial register and $E=A'E_0$ be Eve’s full quantum side information after the announcement. The subnormalized state of Bob and Eve corresponding to outcome $a$ is
\begin{equation}
\tau^a_{BE}=(\mathcal{I}_a\otimes\id_{BE_0})(\rho_{ABE_0}).
\end{equation}
These states satisfy $\tau^\pm\ge0$, $\Tr\tau^+=p$, $\Tr\tau^-=1-p$, and $\Tr_E(\tau^++\tau^-)=\rho_B$, where $p=\Pr(a=1)$. For example, if Alice uses a POVM $\{\Pi^A_a\}_{a=\pm1}$ and retains no quantum memory, then $\tau^a_{BE}=\Tr_A[(\Pi^A_a\otimes\id_{BE})\rho_{ABE}]$. Below we omit the subscript $BE$ and implicitly include identity operators acting on $E$ in Bob’s operators.

Let $S_z=B_0C_z$. The three observables $B_1,S_0,S_1$ from Sec.~\ref{sec:single} are pairwise anticommuting Hermitian unitary operators. By commutativity of early and late observables, the temporal correlation functions are
\begin{align}
\langle B_0 C_z\rangle_{\rm t} = \Tr[S_z(\tau^++\tau^-)].
\end{align}
Define the contributions of Alice’s two outcomes to these quantities as
\begin{equation}
\begin{gathered}
\bm R_a = \bigl(\Tr[S_0\tau^a],\Tr[S_1\tau^a]\bigr),\\
r = \lVert\bm R_++\bm R_-\rVert=\sqrt{
\langle B_0C_0\rangle_{\rm t}^{\,2}+\langle B_0C_1\rangle_{\rm t}^{\,2}},\\
u_- = \Tr(B_1\tau^-).
\label{eq:sm-observedstats}
\end{gathered}
\end{equation}

We certify randomness using the following consequence of anticommutativity.

\begin{lemma}\label{Lemma1}
If $G_1,\dots,G_m$ are pairwise anticommuting Hermitian unitary matrices, $\sigma\ge0$, and $\Tr\sigma=1$, then
\begin{align}
\sum_{j=1}^m\bigl[\Tr(\sigma G_j)\bigr]^2\le 1.
\label{eq:sm-ball}
\end{align}
\end{lemma}

\begin{proof}
For a real unit vector $\bm n=(n_j)$, we have $(\sum_j n_j G_j)^2=\sum_j n_j^2 G_j^2 + \sum_{k<l} n_kn_l(G_kG_l+G_lG_k)=\sum_j n_j^2 \id=\id$, so $\sum_j n_jG_j$ is a Hermitian unitary. Therefore $\Tr(\sigma \sum_j n_jG_j) \le 1$, i.e., $\sum_j n_j\Tr(\sigma G_j) \le 1$. Let $\bm g=(\Tr(\sigma G_j))_j$ be a real vector. If $\bm g=0$, the claim is trivial. Otherwise, take $\bm n=\bm g/|\bm g|$. Finally, $|\bm g|\le 1$, which completes the proof.
\end{proof}

For a normalized state $\omega_{BE}$ shared by Bob and Eve, and a Hermitian unitary observable $G_1$ acting on $B$, let $\Pi_b=\frac{\id+bG_1}{2}$, $b\in\{\pm1\}$ be the projectors of $G_1$. Define the corresponding states on Eve’s system as
\begin{align}
\omega_E^b = \operatorname{Tr}_B\big[(\Pi_b\otimes I)\omega_{BE}(\Pi_b\otimes I)\big] = \operatorname{Tr}_B\big[(\Pi_b\otimes I)\omega_{BE}\big].
\end{align}
Eve’s optimal guessing probability for the outcome of the $G_1$ measurement is
\begin{align}
P_{\rm guess}(G_1|E)_\omega :=
\max_{\{M_b\}}
\sum_{b=\pm1}\Tr(M_b \omega_E^b),
\label{eq:sm-pguess-def}
\end{align}
where the maximization is over binary POVMs $M_\pm\ge0$ satisfying $M_++M_-=\id_E$.

\begin{lemma}\label{Lemma2}
Let $\omega_{BE}$ be a bipartite state, and let $G_1$, $G_2$, and $G_3$ be pairwise anticommuting Hermitian unitary operators acting on $\mathcal{H}_B$. Then
\begin{align}
\bigl[2P_{\rm guess}(G_1|E)_\omega-1\bigr]^2
+\langle G_2\rangle_\omega^2+\langle G_3\rangle_\omega^2
\le1 ,
\label{eq:sm-guessingball}
\end{align}
where $\langle G_i\rangle_\omega = \Tr[(G_i\otimes\id_E)\omega_{BE}]$.
\end{lemma}

\begin{proof}
Define $\Delta_E := \Tr_B\!\left[(G_1\otimes\id_E)\omega_{BE}\right]$. Since $G_1=\Pi_+-\Pi_-$, we have $\Delta_E=\omega_E^+-\omega_E^-$, where $\omega_E^\pm$ are the subnormalized states of Eve corresponding to the two outcomes. Therefore, by the Helstrom bound for minimum-error binary quantum state discrimination~\cite{BaeKwek2015},
\begin{align}
2P_{\rm guess}(G_1|E)_\omega-1
=
|\omega_E^+-\omega_E^-|_1
=
|\Delta_E|_1 ,
\label{eq:sm-helstrom}
\end{align}
where $|X|_1:=\Tr\sqrt{X^\dagger X}$ is the trace norm. Let $E_*$ be the sign operator of $\Delta_E$ on its support space and the identity on its kernel. Then $E_*$ is a Hermitian unitary and
\begin{equation}\label{eq:sm-guess-correlator}
\Tr[(G_1\otimes E_*)\omega_{BE}]
=\Tr(E_*\Delta_E) =2P_{\rm guess}(G_1|E)_\omega-1.
\end{equation}
The three operators $G_1\otimes E_*$, $G_2\otimes\id_E$, and $G_3\otimes\id_E$ are pairwise anticommuting Hermitian unitary operators. Applying Eq.~\eqref{eq:sm-ball} to them and using Eq.~\eqref{eq:sm-guess-correlator} yields Eq.~\eqref{eq:sm-guessingball}.
\end{proof}

\subsection{Proof of Theorem~\ref{thm1}}

Applying Eq.~\eqref{eq:sm-ball} separately to the two conditional states gives
\begin{align}
u_-^2+\lVert\bm R_-\rVert^2\le(1-p)^2,
\quad \lVert\bm R_+\rVert \le p.
\label{eq:sm-negativeball}
\end{align}
Since $r\le\lVert\bm R_+\rVert+\lVert\bm R_-\rVert$, these bounds imply necessity of Eq.~\eqref{eq:compat}, and yield
\begin{equation}\label{eq:sm-positive-vector}
\begin{aligned}
\lVert\bm R_+\rVert
&\ge \max\{0,r-\lVert\bm R_-\rVert\}\\
&\ge \max\{0,r-\sqrt{(1-p)^2-u_-^2}\}=p\zeta_*.
\end{aligned}
\end{equation}

Applying Eq.~\eqref{eq:sm-guessingball} to $\tau^+/p$ with $G_1=B_1$, $G_2=S_0$, and $G_3=S_1$ gives
\begin{align}
P_{\rm guess}(B_1|E,a=1)
\le\frac{1+\sqrt{1-\zeta_*^2}}{2} ,
\label{eq:sm-guessupper}
\end{align}
where Eq.~\eqref{eq:compat} guarantees $0\le\zeta_*\le1$.

To saturate this bound, use the observables in Eq.~\eqref{eq:W}. Assume $0<p<1$ and let $q=1-p$. Let $\ell=\min\{r,\sqrt{q^2-u_-^2}\}$, so that $\zeta_*=\tfrac{r-\ell}{p}$. Define the conditional states
\begin{gather}
\tau^+_{BE}
=p\, (W\otimes\id_E)
|\psi_{\zeta_*}\rangle\!\langle\psi_{\zeta_*}|
(W^\dagger\otimes\id_E),
\label{eq:sm-saturating-plus}\\
\tau^-_{BE}
=\frac{q}{2}\, W\!\left[
\left(\id+\frac{u_-}{q}X+\frac{\ell}{q}Z\right)
\otimes|0\rangle\!\langle0|
\right]W^\dagger
\otimes|0\rangle\!\langle0|_E,
\label{eq:sm-saturating-minus}
\end{gather}
where $|\psi_{\zeta_*}\rangle_{BE} = \sqrt{\frac{1+\zeta_*}{2}}\, |00,0\rangle + \sqrt{\frac{1-\zeta_*}{2}}\, |10,1\rangle$. The tensor factors in $|\psi_{\zeta_*}\rangle$ are ordered as $\mathcal{H}_0\otimes\mathcal{H}_1\otimes\mathcal{H}_E$.

The inequality $u_-^2+\ell^2\le q^2$ guarantees $\tau^-_{BE}\ge0$, and $\Tr\tau^+_{BE}=p$, $\Tr\tau^-_{BE}=q$. Both conditional states can be produced from the same source:
\begin{align}
\rho_{ABE}
=|0\rangle\langle0|_A\otimes\tau^+_{BE}+|1\rangle\langle1|_A\otimes\tau^-_{BE},
\end{align}
where Alice measures $Z$. Eve can purify the source by adding registers that carry only the branch label in the plus branch. The measured statistics are
\begin{equation}
\begin{gathered}
\Tr(B_1\tau^-)=u_-,\\
\langle B_0C_0\rangle_{\rm t}=\langle B_0C_1\rangle_{\rm t}
=-\frac{\ell+p\zeta_*}{\sqrt{2}}=-\frac{r}{\sqrt{2}}.
\end{gathered}
\end{equation}
Hence, these states generate the triple $(p,u_-,r)$.

In the plus branch ($a=1$), each outcome $b=\pm1$ of $B_1$ occurs with probability $1/2$. Eve’s corresponding normalized states are
\begin{align}
|e_b\rangle=\sqrt{\frac{1+\zeta_*}{2}}\, |0\rangle
+b\sqrt{\frac{1-\zeta_*}{2}}\, |1\rangle, \qquad
|\langle e_+|e_-\rangle|=\zeta_*.
\end{align}
Using the Helstrom formula~\cite{BaeKwek2015}, we obtain
\begin{align}
P_{\rm guess}(B_1|E,a=1)
=
\frac{1+\sqrt{1-\zeta_*^2}}{2} ,
\end{align}
which saturates Eq.~\eqref{eq:sm-guessupper} for $0<p<1$. When $p=1$, the minus branch is absent; set $\ell=u_-=0$ and use $\tau^+_{BE}$ with $\zeta_*=r$. The case $p=0$ is excluded because the heralding event never occurs.

Combined with the upper bound, this proves Theorem~\ref{thm1} and sufficiency of Eq.~\eqref{eq:compat}.

\subsection{Proof of Theorem~\ref{thm2}}
\label{subsec:separate-attacks}

For $\M_v$, substituting $(p,u_-,r)=(v,1-v,v)$ into Theorem~\ref{thm1} shows that the joint data certify one bit for all $v>0$.

We now determine the randomness certifiable from spatial data alone and from temporal data alone. For the following constructions, we work in the $W$-rotated representation, where
\begin{gather}
\begin{gathered}
B_0=Z\otimes\id,\quad B_1=X\otimes\id,\\
C_0=-\id\otimes\frac{X+Z}{\sqrt{2}},\quad
C_1=\id\otimes\frac{X-Z}{\sqrt{2}},
\end{gathered}
\label{eq:sm-randomness-rotated-observables}\\
\begin{aligned}
\rho_v &= v\ketbra{0}{0}\otimes\ketbra{\Phi^+}{\Phi^+} +(1-v)\ketbra{1}{1}\otimes\ketbra{+-}{+-},
\end{aligned}
\label{eq:sm-randomness-rotated-state}
\end{gather}
with $|+\rangle=\frac{1}{\sqrt{2}}(|0\rangle+|1\rangle)$, $|-\rangle=\frac{1}{\sqrt{2}}(|0\rangle-|1\rangle)$, and $|\Phi^+\rangle=\frac{1}{\sqrt{2}}(|++\rangle+|--\rangle)$.

For spatial data, consider the plus-branch state
\begin{align}
\omega^+_{BE}
=\frac{v}{2}\sum_{s=\pm}\ketbra{s}{s}\otimes\frac{\id}{2}
\otimes\ketbra{s}{s}_E.
\end{align}
In the minus branch, consider the state
\begin{align}
\omega^-_{BE}
=
(1-v)\,
|+\rangle\!\langle+|
\otimes
|-\rangle\!\langle-|
\otimes
|0\rangle\!\langle0|_E ,
\label{eq:sm-ABattack-minus}
\end{align}
where the Hilbert space is $\mathcal{H}_{BE}=\mathcal{H}_0\otimes\mathcal{H}_1\otimes\mathcal{H}_E$. This quantum realization simultaneously reproduces $P_{AB}$ and $P_{AC}$, while Eve can perfectly predict the outcome of $B_1$ in the plus branch. Therefore, even using $P_{AB}$ and $P_{AC}$ together, spatial data cannot certify any conditional private randomness:
\begin{align}
H_{\min}^{\rm cert}(P_{AB})=H_{\min}^{\rm cert}(P_{AC})
=H_{\min}^{\rm cert}(P_{AB},P_{AC})=0
\label{eq:sm-spatial-zero}
\end{align}
for $0<v\le1$.

For temporal data and value $p=v$, the following quantum state gives an attack for $0<v\le1/2$:
\begin{equation}\label{eq:sm-BCattack}
\begin{aligned}
\tau^+_B &= v\ketbra{+-}{+-},\\
\tau^-_B &= v\ketbra{\Phi^+}{\Phi^+}+(1-2v)\ketbra{+-}{+-}.
\end{aligned}
\end{equation}
Since $\tau^+_B+\tau^-_B$ equals Bob’s reduced state in the honest realization, these states reproduce $Q_{BC}$ and $p=v$. Moreover, $\tau^+_B/v=|{+-}\rangle\!\langle{+-}|$ is an eigenstate of $B_1$, so the outcome of $B_1$ is deterministic when $a=1$. Hence,
\begin{align}
H_{\min}^{\rm cert}(Q_{BC},p)=0 ,
\label{eq:sm-temporal-zero}
\end{align}
for $0<v\le \tfrac12$. This proves Theorem~\ref{thm2}.

\subsection{Private Randomness from \texorpdfstring{$Q_{BC}$}{QBC}}
\label{sec:Private-randomness}

For $0<v\le 1/2$, the above attack on temporal data achieves zero conditional min-entropy. We now determine the optimal value for $1/2<v\le1$, with $p=v$. Consider the $W$-rotated representation introduced above [Eqs.~\eqref{eq:sm-randomness-rotated-observables} and~\eqref{eq:sm-randomness-rotated-state}], and define
\begin{align}
D_X=\frac{C_1-C_0}{\sqrt{2}}=\id\otimes X,\qquad
D_Z=-\frac{C_0+C_1}{\sqrt{2}}=\id\otimes Z.
\label{eq:sm-qbc-D}
\end{align}
From the temporal statistics we obtain the following expectation values and correlations:
\begin{equation}\label{eq:sm-qbc-Dmoments}
\begin{gathered}
\langle B_1\rangle=1-v,\qquad \langle D_X\rangle=v-1,\\
\langle B_1 D_X\rangle=2v-1,\quad \langle B_0 D_Z\rangle=v,
\end{gathered}
\end{equation}
where $B_y$ and $C_z$ are given by Eq.~\eqref{eq:sm-randomness-rotated-observables}.

\begin{lemma}\label{Lemma3}
{\sloppy For any quantum realization $\rho_B$ compatible with $(Q_{BC},p)$, we have $\langle{+-}|\rho_B|{+-}\rangle=1-v$, and the support of $\rho_B$ lies entirely in $\operatorname{span}\{|\Phi^+\rangle,|{+-}\rangle\}$. Here $|\Phi^+\rangle = \frac{1}{\sqrt{2}}(|++\rangle+|--\rangle)$ and $|\pm\rangle=\frac{1}{\sqrt{2}}(|0\rangle\pm|1\rangle)$.\par}
\end{lemma}
\begin{proof}
Since $B_1=X\otimes\id$ and $D_X=\id\otimes X$, their joint outcome probabilities are the diagonal entries of $\rho_B$ in the $X$ basis. The moments in Eq.~\eqref{eq:sm-qbc-Dmoments} give
\begin{equation}
\begin{gathered}
\langle-+|\rho_B|-+\rangle = 0,\\
\langle+-|\rho_B|+-\rangle = 1-v,\\
\langle++|\rho_B|++\rangle+\langle--|\rho_B|--\rangle = v.
\end{gathered}
\end{equation}
Positivity requires that the row and column corresponding to $|{-+}\rangle$ both vanish. In this basis, $B_0 D_Z=Z\otimes Z$ swaps $|{++}\rangle$ and $|{--}\rangle$, and swaps $|{+-}\rangle$ and $|{-+}\rangle$. Since the latter pair contributes zero, $\langle B_0 D_Z\rangle=v$ implies $2\,\mathrm{Re}\langle++|\rho_B|--\rangle=v$. Therefore, the vector $(|++\rangle-|--\rangle)/\sqrt{2}$ also has zero weight, and the support lies only on $|\Phi^+\rangle$ and $|{+-}\rangle$.
\end{proof}

Let $P$ be the projector onto $\operatorname{span}\{|\Phi^+\rangle,|{+-}\rangle\}$, and let $\tau^+_{BE}$ be the plus-branch state with trace $v$. Since $\tau^+_B\le\rho_B$, its support lies within the range of $P$. The restriction of $B_1$ to this support is $PB_1P=|{+-}\rangle\!\langle{+-}|$. Hence, the difference between Eve’s subnormalized conditional states for the two outcomes of $B_1$ is the positive operator $J_E=\langle{+-}|\tau^+_{BE}|{+-}\rangle$, with $\Tr J_E\le\min\{v,1-v\}$. Applying the Helstrom formula to $\tau^+_{BE}/v$ gives
\begin{equation}\label{eq:sm-qbc-guessbound}
P_{\rm guess}(B_1|E,a=1)
=\frac12\left(1+\frac{\Tr J_E}{v}\right) \le \min\left\{1,\frac{1}{2v}\right\}.
\end{equation}

It remains to show that this bound is attainable. For $0<v\le1/2$, attainability was already established in Eq.~\eqref{eq:sm-BCattack}. For $1/2\le v\le1$, take $\tau^+_B= (1-v)|{+-}\rangle\!\langle{+-}| + (2v-1)|\Phi^+\rangle\!\langle\Phi^+|$ and $\tau^-_B= (1-v)|\Phi^+\rangle\!\langle\Phi^+|$, so that
\begin{align}
\tau^+_B+\tau^-_B = v|\Phi^+\rangle\!\langle\Phi^+|+(1-v)|{+-}\rangle\!\langle{+-}| ,
\end{align}
which is exactly Bob’s reduced state in the honest realization. Therefore, these states reproduce all temporal data $Q_{BC}$ and $p=v$. The normalized plus-branch state $\tau^+_B/v$ has weight $(1-v)/v$ on $|{+-}\rangle$ and weight $(2v-1)/v$ on $|\Phi^+\rangle$. Bob’s trusted measurement of $B_1=X\otimes\id$ returns $+1$ with probability $1$ and $1/2$ on these states, respectively. Hence, the success probability of always guessing $+1$ is
\begin{align}
\frac{1-v}{v}+\frac{2v-1}{2v}=\frac{1}{2v}.
\end{align}
This saturates the upper bound in Eq.~\eqref{eq:sm-qbc-guessbound}. Therefore,
\begin{align}
\sup_{\mathcal{Q}(Q_{BC},p)}
P_{\rm guess}(B_1|E,a=1)
=\min\left\{1,\frac{1}{2v}\right\},
\label{eq:sm-qbc-fullcurve}
\end{align}
so that $H_{\min}^{\rm cert}(Q_{BC},p)=\max\{0,\log_2(2v)\}$ for $v>0$.

\section{Entropy Bound Against Sequential Attacks}
\label{app:sequential}

\subsection{Affine Entropy Bound}

Define $M=-(S_0+S_1)/\sqrt{2}$. Then the statistic in Eq.~\eqref{eq:seq-statistic} is $s=\Tr[M(\tau^++\tau^-)]$. Since $S_0$ and $S_1$ anticommute with each other and both anticommute with $B_1$, $M$ is a Hermitian unitary operator that anticommutes with $B_1$.

Applying Lemma~\ref{Lemma1} to the quantum state $\tau^-/(1-p)$ gives
\begin{align}
u_-^2+
\left[\Tr(M\tau^-)\right]^2
\le (1-p)^2 .
\label{eq:sm-seq-negative-branch}
\end{align}
Therefore,
\begin{align}
\Tr(M\tau^+)=s-\Tr(M\tau^-)
\ge s-\sqrt{(1-p)^2-u_-^2}.
\label{eq:sm-seq-first-bound}
\end{align}

For any $\eta>0$, the inequality $\sqrt{ab}\le(\eta a+\eta^{-1}b)/2$ for $a,b\ge0$ gives
\begin{align}
\Tr(M\tau^+)\ge L_\eta,
\label{eq:seq-Leta-proof}
\end{align}
where $L_\eta$ is the affine expression defined in Sec.~\ref{sec:sequential}. This bound also holds when $p=1$, since then $\tau^-=0$. For $p>0$, define $\xi=\max\{0,L_\eta\}/p\in[0,1]$. By definition of $M$, we have $\Tr(M\tau^+)\le|\bm R_+|$. Lemma~\ref{Lemma2} then yields
\begin{equation}
\begin{aligned}
P_{\rm guess}(B_1|E,a=1)&\le \tfrac12(1+\sqrt{1-\xi^2}),\\
H(B_1|E,a=1)&\ge H_{\min}(B_1|E,a=1)\ge h(\xi).
\end{aligned}
\end{equation}

For $x\le 1$, the function $x\mapsto h(\max\{0,x\})$ is convex, so its tangent at $\xi_0$ gives
\begin{equation}
h(\max\{0,x\})\ge h(\xi_0)+h'(\xi_0)(x-\xi_0).
\end{equation}
Set $x=L_\eta/p$. The event $J_i=\mathrm{G}$, $a_i=1$ occurs with probability $(1-\gamma)p$ and is known from the public record. Only rounds with $J_i=\mathrm{G}$ and $a_i=1$ contribute entropy, since $X_i=\perp$ otherwise. Multiplying the tangent bound by the retention probability yields Eq.~\eqref{eq:tradeoff}. When $p=0$, Eq.~\eqref{eq:seq-Leta-proof} gives $L_\eta\le 0$, so $F\le 0$. The bound remains valid even when the conditional system includes $\widetilde E_{i-1}$, because the guessing probability bound holds for any quantum extension.

\subsection{Conditions for Generalized Entropy Accumulation}

Let $E_{i-1}$ contain the adversary’s quantum memory and the public record $\mathsf{C}^{i-1}$. The channel $\mathcal{N}_i$ describes one round of the protocol in Sec.~\ref{sec:sequential}, including the update of the public record. Its outputs are $X_i$, $E_i$, and a classical copy $\mathsf{C}_i$ of the $i$-th round public record. Therefore, the GEAT score register $\mathsf{C}_i$ can be recovered from the public record in $E_i$. The full public record $\mathsf{C}^n$ can be read from $E_n$ without disturbing $X^n E_n$. This implements the classical register reconstruction required by the generalized entropy accumulation theorem~\cite{MetgerFawziSutterRenner2024}.

Since Bob carries no quantum memory across rounds, the honest-party memory register $R_i$ is trivial. Because retained outputs do not feed back into later rounds, the no-signaling condition required by GEAT holds for the marginal channel obtained by tracing out $X_i\mathsf{C}_i$. For any input to $\mathcal{N}_i$ and any purifying reference system, the expected value of the public score yields the corresponding $(p,u_-,s)$, so Eq.~\eqref{eq:tradeoff} lower-bounds the single-round entropy when the distribution of output scores is $q$. The finite score alphabet and fixed $\gamma,\eta,\xi_0$ yield an affine tradeoff function with bounded coefficients. For fixed smoothing parameter and fixed positive lower bound on the acceptance probability, Theorem 4.3 of Ref.~\cite{MetgerFawziSutterRenner2024} gives Eq.~\eqref{eq:sequentialentropy}.

\section{Proof of the Randomness Bound from ZCN Robustness}
\label{app:zcn-randomness}

Using the subnormalized states $\tau^a_{BE}$ defined in Appendix~\ref{app:randomness}, let $p_a=\Tr\tau^a$ be the probability of Alice outputting $a$. For each outcome $a$ with $p_a>0$, define the conditional joint probability
\begin{align}
Q_a(b,c|y,z)=\frac{1}{p_a}\Tr\!\left[
\frac{\id+bB_y}{2}\frac{\id+cC_z}{2}\tau^a\right].
\label{eq:sm-conditional-BC}
\end{align}
Since $[B_y,C_z]=0$, the marginals of $Q_a$ are independent of the other party’s setting. Hence, $Q_a$ is a no-signaling quantum behavior in a valid $B$–$C$ bipartite description. The hypothetical joint behavior $P_{\rm hyp}(a,b,c|y,z)=p_a Q_a(b,c|y,z)$ reproduces all observed pairwise distributions.

Let $\mu_a=\max\{2,\max_k S_k(Q_a)\}$ be the maximum of $2$ and the eight CHSH expressions of $Q_a$, and let $\nu_a=(\mu_a-2)/2$. The Tsirelson bound gives $2\le \mu_a\le2\sqrt{2}$. For the uniform local behavior $U(b,c|y,z)=1/4$ over all $b,c\in\{\pm1\}$ and $y,z\in\{0,1\}$, define $L_a=\frac{Q_a+\nu_a U}{1+\nu_a}$. Then $S_k(L_a)=\frac{S_k(Q_a)}{1+\nu_a}\le \frac{\mu_a}{1+(\mu_a-2)/2}=2$. Since $L_a$ is a normalized, non-negative, no-signaling behavior satisfying all CHSH inequalities, it is Bell-local by Fine’s theorem~\cite{Fine1982}. For each $a$, let $\M_a^L$ and $\M_a^U$ denote the spatiotemporal behaviors obtained by adding Alice’s deterministic output $a$ to $L_a$ and $U$, respectively. Hence, $\M_a^L,\M_a^U\in\CST{0}$. Define $R=\sum_a p_a \nu_a$. For $R>0$, let
\begin{equation}
\M_1=\frac{1}{1+R}\sum_{a=\pm1}p_a(1+\nu_a)\M_a^L,\quad \M_2=\frac{1}{R}\sum_{a=\pm1}p_a\nu_a\M_a^U.
\end{equation}
By convexity, $\M_1,\M_2\in\CST{0}$. Averaging the decomposition $Q_a=(1+\nu_a)L_a-\nu_a U$ over branches with weights $p_a$ gives $\M=(1+R)\M_1-R\M_2$. By Eq.~\eqref{eq:robustness},
\begin{equation}\label{eq:sm-ZCN-CHSH}
\mathcal{N}_{\rm ST}(\M)
\le R=\sum_{a=\pm1}p_a\nu_a=\frac12\left(\sum_{a=\pm1}p_a\mu_a-2\right)
\le \sqrt{2}-1.
\end{equation}
For $R=0$, the decomposition on each branch directly gives $\M\in\CST{0}$, so the same bound still holds.

For any fixed early input and arbitrary quantum side information, a valid quantum CHSH guessing probability bound is~\cite{Pironio2010,AcinMassarPironio2012}
\begin{align}
P_{\rm guess}(B_1|E,A=a)\le f(\mu_a)
\end{align}
where $f(x)=\frac12(1+\sqrt{2-x^2/4})$. The commuting early and late measurement algebras satisfy the assumptions of this bound. Since $f$ is concave and decreasing on $[2,2\sqrt{2}]$,
\begin{equation}\label{eq:sm-ZCN-guess}
P_{\rm guess}(B_1|E,A)
\le\sum_a p_a f(\mu_a)\le f\!\left(\sum_a p_a\mu_a\right)
\le f\!\left(2+2\mathcal{N}_{\rm ST}(\M)\right).
\end{equation}
Taking $-\log_2$ proves the robustness bound in the main text.

\section{Forward-Communication Models and the nonclassicality}
\label{app:forward}

\subsection{Bounded Forward Communication}

The marginal conditions in Eq.~\eqref{eq:forward-projections} hold for every value of the unused input. In particular, the $A$–$C$ marginal must be independent of $y$, even though the late response may depend on the message.

Absorbing all local randomness into the shared variable $\lambda$, we need only consider deterministic strategies. For each $\lambda$, let $\alpha_x$ and $\beta_0$ be the assigned outputs at $A$ and $B$, and let $\gamma_z$ be the assigned output at $C$ given the message sent at $y=0$. By Eq.~\eqref{eq:forward-projections}, the model must reproduce $P_{AC}(a,c|x,z)$ for every $x,z$ at this fixed $y$. It follows that $S_{AC}=\sum_\lambda q_\lambda s_\lambda$, where $s_\lambda=\alpha_0(\gamma_0+\gamma_1)+\alpha_1(\gamma_0-\gamma_1)$.

For each deterministic strategy, $s_\lambda\in\{+2,-2\}$. Let $w_-=\sum_{\lambda:\, s_\lambda=-2}q_\lambda$ be the total weight of strategies with $s_\lambda=-2$. The remaining strategies satisfy $s_\lambda=+2$ with total weight $1-w_-$. Therefore
\begin{align}
S_{AC}=2(1-w_-)-2w_-,
\qquad w_-=\frac{2-S_{AC}}{4}.
\end{align}

Every deterministic strategy with $\alpha_0=\beta_0=-1$ satisfies at least one of the following: $\beta_0=\gamma_0=-1$, $\beta_0=\gamma_1=-1$, or $s_\lambda=-2$. Indeed, if either late output $\gamma_z$ is $-1$, then $\beta_0=\gamma_z=-1$ at that setting. Otherwise, $\gamma_0=\gamma_1=+1$ and $s_\lambda=2\alpha_0=-2$. Therefore, the total weight of strategies satisfying $\alpha_0=\beta_0=-1$ is at most the sum of the weights of strategies satisfying each of the three conditions. Using Eq.~\eqref{eq:forward-projections}, we obtain
\begin{align}
P_{AB}(-1,-1|0,0)
\le \sum_{z=0}^{1} Q_{BC}(-1,-1|0,z)+w_- .
\end{align}
Substituting $w_-=(2-S_{AC})/4$ yields Eq.~\eqref{eq:Kbound}. Since $\gamma_z$ can depend on the full message sent at $y=0$, this bound holds for any amount of forward communication. Equality can be achieved by a zero-communication deterministic strategy when $\alpha_0=\beta_0=-1$ and $\gamma_0=\gamma_1=+1$.

\subsection{A Classical Model with One-Bit Communication}

We construct a classical model that reproduces the spatiotemporal behavior $\M_v$ of the main text using only one bit of communication from $B$ to $C$. For the quantum state $\rho_v$ in Eq.~\eqref{eq:rhov}, the conditional joint probabilities defined in Eq.~\eqref{eq:sm-conditional-BC} are $Q_a(b,c|y,z)=\frac{1}{p_a}\Tr\!\big( \rho_v\bigl(\Pi^A_{a|x}\otimes\Pi^B_{b|y}\Pi^C_{c|z}\bigr) \big)$, where $p_{1}=v$ and $p_{-1}=1-v$. Only branches with $p_a>0$ are used. Since $A_0=A_1=Z$, these probabilities are independent of $x$. Let $Q_a(b|y)$ and $Q_a(c|z)$ denote its marginals; they are independent of the other setting because $[B_y,C_z]=0$. For each $a,y$, define $R_y^a(b,c_0,c_1) =\frac{1}{Q_a(b|y)} Q_a(b,c_0|y,0)Q_a(b,c_1|y,1)$, setting the corresponding terms to zero when $Q_a(b|y)=0$. This is a non-negative, normalized distribution whose $(b,c_z)$ marginals are $Q_a(b,c_z|y,z)$.

Draw $a$ with probability $p_a$. Conditioned on $a$, draw $(b_0,c_{00},c_{01})$ from $R_0^a$ and $(b_1,c_{10},c_{11})$ from $R_1^a$ independently, and store $\lambda=(a,b_0,c_{00},c_{01},b_1,c_{10},c_{11})$ as the shared variable. Alice outputs the stored $a$ for any input. Bob outputs $b_y$ and sends a one-bit message $\mu=y$; the late device outputs $c_{yz}$ for input $z$. The resulting model has the form of Eq.~\eqref{eq:Hm} with $m=1$, and its marginals satisfy
\begin{align}
\begin{gathered}
\sum_{c,\mu}P_{\rm hyp}^{(1)}
=p_aQ_a(b|y)=P_{AB}(a,b|x,y),\\
\sum_{a,\mu}P_{\rm hyp}^{(1)}
=\sum_a p_aQ_a(b,c|y,z)=Q_{BC}(b,c|y,z),\\
\sum_{b,\mu}P_{\rm hyp}^{(1)}
=p_aQ_a(c|z)=P_{AC}(a,c|x,z).
\end{gathered}
\end{align}
Here $P_{\rm hyp}^{(1)}$ denotes $P_{\rm hyp}^{(1)}(a,b,c,\mu|x,y,z)$. In particular, the last equality holds for both values of $y$, as required by Eq.~\eqref{eq:forward-projections}. Therefore, $\M_v\in\CST{1}$ for $0\le v\le1$. Combined with Proposition~\ref{prop:threshold}, this proves $\CST{0}\subsetneq\CST{1}$.

\subsection{Generalized \texorpdfstring{$W$}{W}-State with Classical Pairwise Behaviors}

For each fixed $(x,y,z)$, the Born rule gives the joint probability $P(a,b,c|x,y,z)=\langle\Psi_p|\, \Pi^A_{a|x}\otimes\Pi^B_{b|y}\, \Pi^C_{c|z}\, |\Psi_p\rangle$. Its three pairwise marginals are $P_{AB}$, $P_{AC}$, and $Q_{BC}$. Let $q=1-p$, $d=2p-1$, and $g=\sqrt{2p(1-p)}$. The single-event averages are
\begin{equation}
\langle A_0\rangle=-q,\quad \langle B_0\rangle=d,\quad
\langle C_z\rangle=q\cos\phi,\quad \langle A_1\rangle=\langle B_1\rangle=0.
\end{equation}
The pairwise correlation functions are
\begin{equation}\label{eq:sm-Wcorrelators}
E_{AB}=\begin{pmatrix}q&0\\0&g\end{pmatrix},\quad E_{AC}=\begin{pmatrix}
d\cos\phi & d\cos\phi\\
p\sin\phi & -p\sin\phi
\end{pmatrix},\quad E_{BC}=\begin{pmatrix}
-q\cos\phi & -q\cos\phi\\
g\sin\phi & -g\sin\phi
\end{pmatrix}.
\end{equation}
Each matrix element is indexed by the settings of the two events, e.g., $(E_{AB})_{xy}=\langle A_x B_y\rangle_{\rm s}$. These matrices together with the single-event means fully determine the three binary-outcome behaviors. In Eq.~\eqref{eq:Kbound}, the individual terms are $S_{AC}=2(d\cos\phi+p\sin\phi)$, $P_{AB}(-1,-1|0,0)=q$, and $Q_{BC}(-1,-1|0,z)=q(1-\cos\phi)/2$ for both $z$, which yields Eq.~\eqref{eq:W-K}. The maximum absolute values of the CHSH expressions in Sec.~\ref{sec:forward} are obtained by maximizing the signed sums of the four entries of each correlation matrix, with the product of the four signs equal to $-1$.

\bibliography{refs}

\end{document}